%% file: main.tex
\def\draft{0}
\def\llncs{0}
\def\anon{0}

\def\showtableofcontents{1}

\ifnum\llncs=0
\documentclass[11pt,letterpaper]{article}
\usepackage{fullpage}
\else
\documentclass{llncs}
\fi

\usepackage{graphicx} %

\usepackage{macros}
\include{macros}

\usepackage{blindtext}
\usepackage{titling}
\usepackage{array}
\preauthor{\begin{center}
    \large \lineskip .75em%
        \begin{tabular}[t]{>{\centering\arraybackslash}p{.45\textwidth}}}
        \postauthor{\end{tabular}\par\end{center}}
\makeatletter
\renewcommand\and{%
  \end{tabular}%
  \hfill
  \begin{tabular}[t]{>{\centering\arraybackslash}p{.45\textwidth}}}%
  \makeatother

\begin{document}

\title{Near-Optimal One-Way Functions, Direct Product Hardness \\ and Hash Functions from iO and NP versus coNP}
\ifnum\anon=0
    \author{Rahul Ilango\\IAS \and Alex Lombardi\\Princeton University\and Yaxin Tu \\ Princeton University}
    \date{December 29, 2026}
\else
    \author{Anonymous}
    \date{}
\fi

\maketitle

\ifnum\llncs=0
\pagenumbering{gobble} 
\fi

\input{0.5-abstract}

\ifnum\showtableofcontents=1
{
\newpage
\tableofcontents
\thispagestyle{empty}
}
\fi
\newpage

\pagenumbering{arabic}

\input{1-intro}
\input{2-prelim}

\input{3-OWF}

\input{4-OWP}
\input{5-OIHF}

\input{AI-disclosure}

\ifnum\anon=0
\fi 

\ifnum\llncs=1
    \bibliographystyle{splncs04}
    \bibliography{abbrev3,crypto,refs.bib}
\else
    \bibliographystyle{alpha}
    \bibliography{abbrev3,crypto,refs.bib}
\fi

\newpage

\end{document}

%% file: macros.tex
\newcommand{\algo}{A}
\renewcommand{\coAM}{{\sf coAM}}

\renewcommand{\deg}[2]{\mathsf{deg}_{#1}(#2)}
\newcommand{\ary}[1]{{\bf #1}}
\newcommand{\im}{{\rm Im}}
\newcommand{\permute}{{\sf Permute}}

\newcommand{\nCAPP}{\mathsf{nmCAPP}}
\newcommand{\inof}{{\rm i.o.}}

\newcommand{\UNSAT}{\mathsf{UNSAT}}

\newcommand{\subexpnegl}{2^{-\lambda^{\Omega(1)}}}

%% file: 0.5-abstract.tex
\begin{abstract}
    We show that the mild co-nondeterministic hardness assumption $\mathsf{NP}\not\subset \text{i.o.}\mathsf{coAM}$ (or $\mathsf{NP}\not\subset \text{i.o.}\mathsf{coNP}/\mathsf{poly}$) suffices to overcome several barriers in cryptographic constructions. Specifically, by combining this assumption with sub-exponentially secure indistinguishability obfuscation and sub-exponentially secure one-way functions, we build:

    \begin{itemize}
        \item One-way functions with near-optimal security: for functions on $n$-bit inputs, polynomial-time adversaries successfully invert with probability at most $2^{n^\epsilon}\cdot 2^{-n}$.
        \item One-way product functions (Holmgren-Lombardi, FOCS 2018) with near-optimal (close to $2^{-kn}$) $k$-fold security.
    \end{itemize}

    To our knowledge, these are the first cryptographic constructions showing the near-optimality of brute force algorithms under quantitatively standard (sub-exponential) assumptions. 

    More generally, for any $k$-ary relation $R$ defined on hash function outputs $(y_1, \hdots, y_k)$, we prove that an obfuscated puncturable PRF is $R$-output intractable  under the first two assumptions plus the assumption that $\mathsf{NP}[\frac{1}{k}\log(1/\mu)]\not\subset \text{i.o.}\mathsf{coAM}$,  where $\mu = \mu(R) = \negl(n)$ denotes the sparsity of $R$ and $\mathsf{NP}[\ell]$ denotes $\mathsf{NP}$ with witness length restricted to $\ell = \ell(n)$. As noted by Zhandry (CRYPTO 2016), the related assumption $\mathsf{NP}[\omega(\log n)]\not\subset \text{i.o.}\mathsf{BPP}$ is necessary for the desired conclusion.

    Finally, using the ``permutable PRPs'' of Shmueli and Zhandry (CRYPTO 2025), we give constructions that are (families of) \emph{permutations} on $\{0,1\}^n$, and additionally assuming ``pseudorandom obfuscation'' (Branco et al, CRYPTO 2025), we give public-coin instantiations of the result.

\end{abstract}

%% file: 1-intro.tex
\section{Introduction}
\label{sec:introduction}

The standard definition of a one-way function $f$ requires that every polynomial-time adversary invert $f$ on $y=f(x)$ with only negligible probability over a uniformly random input $x$. In this work, we focus on two important questions related to the hardness of one-way functions:

\begin{itemize}
   \item What is the maximum inversion probability of a polynomial-time OWF inversion algorithm?
   \item Are there OWFs whose inversion hardness provably amplifies under parallel repetition?
\end{itemize}
Since these questions cannot be answered outright without resolving $\mathsf{P}$ vs. $\mathsf{NP}$, we instead ask which computational hardness assumptions suffice to answer them.
\paragraph{Near-optimally secure OWFs.} The best known \emph{generic algorithms} for breaking one-way functions\footnote{In the non-uniform security model, it is known that any \emph{fixed} OWF can be broken by algorithms that outperform brute force~\cite{STOC:HirIlaWil24,ITCS:MazPas24}. In this work, we focus on (keyed) families of OWFs, where no such attack is known.} run in time $T$ and succeed with probability roughly $T\cdot 2^{-n}$, where $n$ is the OWF input length. In particular, known generic polynomial-time attacks achieve inversion probability $\poly(n) \cdot 2^{-n}$. Such quantitative considerations matter in practical cryptography: for example, the biclique attack on AES-128 has a computational cost of about $2^{126}$~\cite{AC:BogKhoRec11}.

Our first question asks whether this dependence is close to tight. For example, is there some polynomial-time ``shortcut'' that breaks an OWF with probability $2^{-n/2}$? This question is particularly timely in light of recent claims of a subexponential ($2^{o(n)}$)-time algorithm for $k$-SAT~\cite{OAI:The-Exponential-Time-Hypothesis-is-False-October-25-2026,Anthropic:SubexponentialSAT26}. In particular, even a subexponential-time algorithm for \emph{Circuit-SAT} is \emph{not} known to yield \emph{polynomial-time} (or $2^{n^\epsilon}$-time) search algorithms whose success probabilities substantially improve on brute-force guessing. Thus, ruling out such shortcuts in these smaller time regimes may require a significantly weaker assumption than ruling out subexponential-time algorithms.

We study this through the lens of (near-)optimal security, following~\cite{FOCS:HolLom18,FOCS:IlaLom25}, and focusing on algorithms running in polynomial or subexponential ($2^{n^\epsilon}$) time. We consider the following specific variant: a one-way function family is \textbf{near-optimally secure} in the polynomial-time regime if, for every polynomial-time\footnote{Our results can also be extended to adversaries running in time $2^{n^{o(1)}}$.} adversary $A$, the inversion probability of $A$ is at most $2^{n^{o(1)}} \cdot 2^{-n}$. That is, naive guessing is close to optimal in this parameter regime. We ask:

\begin{question}\label{question:optimal-OWFs}
    Under what assumptions can we build OWFs with near-optimal security?
\end{question}
Relatively little is known about this question. Ilango and Lombardi~\cite{FOCS:IlaLom25} prove that such OWFs exist assuming subexponentially secure indistinguishability obfuscation ($\iO$), together with the assumption that Circuit-SAT is near-optimally hard (in the same sense) in the worst case. In turn, this follows from the assumption that Circuit-SAT requires time $2^{-n^{o(1)}}\cdot 2^{n}$. If we settle for a slightly weaker inversion probability bound of $2^{-(1-o(1))n}$, a result of Paturi and Pudl\'ak~\cite{STOC:PatPud10} allows us to replace this last assumption with the assumption that Circuit-SAT has no worst-case algorithm running in time $2^{n^{1-o(1)}}$. However, all of these options assume nearly exponential worst-case complexity for Circuit-SAT, a strong fine-grained hardness assumption.

\paragraph{One-Way Product Functions.}
Our second question concerns \emph{product one-wayness}~\cite{TCC:DJMW12,FOCS:HolLom18}. Given a one-way function $f$ and $t$ outputs $f(x_1),\ldots,f(x_t)$ on independent uniform inputs, how hard is it to simultaneously invert all $t$ challenges? The brute-force algorithm runs in time $T$ and achieves success probability roughly $(T/2^n)^t$; in particular, it is plausible for the success probability of simultaneous inversion to decay exponentially in $t\cdot n$. On the other hand, despite the intuitive appeal of parallel repetition, \emph{certain} OWF families provably do not admit such hardness amplification~\cite{TCC:DJMW12}. In fact, an informal argument of Rudich indicates that it may be challenging to prove such hardness amplification beyond the critical $2^{-n}$ threshold from a more standard hardness assumption. Following~\cite{FOCS:IlaLom25}, we ask:

\begin{question}\label{question:OWPFs}
    What computational assumptions imply OWPFs?
\end{question}

Again, relatively little is known about this question. Ilango and Lombardi~\cite{FOCS:IlaLom25} constructed OWPFs with optimal time--success tradeoffs using subexponentially secure $\iO$ and one-way functions, together with the assumption that refuting Circuit-SAT requires nondeterministic circuits of nearly brute-force size. This is an even stronger assumption than the previous one, motivating us to reduce or remove our reliance on it. Their result leaves a glimmer of hope for accomplishing this: in some special parameter regimes---for example, when $t=n$ and one only seeks a simultaneous inversion probability slightly below $2^{-n}$, rather than close to $2^{-tn}$---it relies on the much weaker assumption that $\mathsf{NP}\not\subset \mathsf{coNP}/\mathsf{poly}$.

\subsection{Our Results}
We construct OWFs and OWPFs with near-optimal hardness in the polynomial-time regime, \emph{without} making any optimal hardness assumptions!

More precisely, for every fixed $0<\epsilon<1$, our probability bounds have an additive $n^\epsilon$ loss in the exponent per inversion challenge. To obtain security against polynomial-size adversaries, we assume subexponentially secure $\iO$ and\footnote{We also need subexponentially secure puncturable PRFs, but we observe (see \Cref{lem:pprf_from_NPvscoNP}) that the two assumptions stated here imply the third.}
\begin{equation}\label{eq:intro-complexity-assumption}
    \NP\not\subseteq\mathrm{i.o.}\text{-}\coNP/\poly. \nonumber
\end{equation}
Alternatively, in order to obtain uniform hardness, it suffices to assume that $\NP\not\subseteq \mathrm{i.o.}\text{-}\mathsf{coAM}$ (see \cref{par:oihf-nonuniform}). In other words, standard subexponential assumptions along with \emph{polynomial-time} co-nondeterministic hardness can be used to build near-optimally secure OWFs and OWPFs!

Our OWF result is formally stated as follows. 
\begin{theorem}[Near-optimal OWFs; see \Cref{thm:owf}]\label{thm:intro-owf}
    Assuming sub-exponential $\iO$ and $\NP \not\subseteq\mathrm{i.o.}\text{-}\coNP/\poly$, for every constant $\epsilon$, there is an efficiently sampleable family $\mathcal F$ of functions $f:\zo^n\to\zo^n$ such that for every polynomial-size adversary $\mathcal A$, for all sufficiently large $n$,
    \[
        \Pr_{f\gets\mathcal F,\,x\gets\zo^n}
        \bigl[f(\mathcal A(f,f(x)))=f(x)\bigr]
        \leq 2^{-n+n^\epsilon}.
    \]
\end{theorem}
\noindent This is a special case of our OWPF result, stated below. 

\begin{theorem}[Near-optimal OWPFs, informal; see \Cref{thm:OIHF,par:oihf-owpf}]\label{thm:intro-owpf}
    Assuming sub-exponential $\iO$ and $\NP \not\subseteq\mathrm{i.o.}\text{-}\coNP/\poly$, for every constant $\epsilon$ and every $t(n) = \poly(n)$, there is an efficiently sampleable family $\mathcal F$ of functions $f:\zo^n\to\zo^n$ such that every polynomial-size adversary $\mathcal A$ simultaneously inverts $t(n)$ challenges with probability at most
    \[
        2^{-tn+tn^\epsilon} = 2^{-t(n - n^\epsilon)}.
    \]
\end{theorem}
This implies that our OWF family satisfies nearly optimal hardness amplification under $t$-fold parallel repetition, again under standard sub-exponential assumptions plus a minimal co-nondeterministic hardness assumption.

Compared with the results of \cite{FOCS:IlaLom25}, we remark that our OWFs and OWPFs lose a factor of $2^{n^\epsilon}$ in their inversion hardness guarantee, while \cite{FOCS:IlaLom25} can derive hardness arbitrarily close to optimal under sufficiently strong (near-optimal) assumptions.

Our main takeaway from these results is that in the cryptographic setting, achieving security with extreme \emph{probability} parameters may be a significantly easier task, and require significantly weaker assumptions, than security against algorithms running in brute force time. 

\paragraph{Two extensions: permutations and public-coin candidates.}
As in prior works, our candidate OWF/OWPF is an obfuscated puncturable PRF $\iO(F_s)$. In this work, we additionally prove two extensions of \cref{thm:intro-owf,thm:intro-owpf} achieving stronger OWF variants. First (see \cref{thm:owp,par:oihf-owpf}), we show that if we replace the PRF with an output-permutable pseudorandom permutation~\cite{C:ShmZha25}, we can prove that the obfuscated pseudorandom permutation is a near-optimally secure \emph{trapdoor (product) permutation} family. That is, we can instantiate our results using permutations on $\{0,1\}^n$; in particular, this gives an optimal $t$-fold parallel repetition theorem for a family of one-way (and even trapdoor!) permutations.\footnote{Trapdoor functions are usually thought of as bad candidates for parallel repetition, because you can guess the trapdoor once and invert all instances. Our TDP avoids this issue by having a trapdoor of size larger than $tn$. }

Second, using pseudorandom obfuscation~\cite{10.1007/978-3-032-01901-1_21,cryptoeprint:2026/741}, we obtain \emph{public-coin} candidates whose public function description is a uniformly random string. In particular, due to the recent construction of \cite{cryptoeprint:2026/741}, we obtain public-coin OWFs and OWPFs with near-optimal security additionally assuming the  subexponential decomposed LWE assumption. 

\subsection{Extension to Output-Intractable Hashing}

By a connection due to \cite{FOCS:HolLom18}, we know that building OWPFs as in \cref{thm:intro-owpf} has implications for cryptographic hash functions. As an example, \cref{thm:intro-owpf} immediately implies a construction of collision-resistant hash functions (CRHFs) from the same assumptions.

\begin{corollary}[Collision resistance, informal; see \Cref{thm:OIHF}]\label{cor:intro-crhf}
    \emergencystretch=1em
    Subexponentially secure $\iO$ and $\NP\not\subseteq\mathrm{i.o.}\text{-}\coNP/\poly$ imply collision-resistant hash functions, even with near-optimal security against polynomial-size adversaries. For security against uniform polynomial-time adversaries, $\NP\not\subseteq\mathrm{i.o.}\text{-}\coAM$ suffices in place of the nonuniform complexity assumption.
\end{corollary}
\cite{FOCS:IlaLom25} already built the weaker notion of \emph{distributional} collision-resistant hash functions (with $(\poly, \negl)$-security) under the same assumptions, but required $2^{n/2}$ hardness of refuting Circuit-SAT in order to get CRHFs. This demonstrates that our minimal non-deterministic hardness assumption suffices to circumvents the black-box separation of CRHFs from $\iO$ and (even optimally secure) OWFs \cite{EC:Simon98,FOCS:AshSeg15,FOCS:HolLom18}. 

\paragraph{Output intractability.}
More generally, for a relation $R\subseteq(\zo^m)^t$, output intractability (\cref{def:output-intratability}) requires that it is hard, given $H$, to find distinct inputs $x_1,\ldots,x_t$ such that
\[
    (H(x_1),\ldots,H(x_t))\in R.
\]
We prove \cref{thm:intro-owpf} as a consequence of a quantitatively clean construction of output-intractable hash functions. The strength of the non-deterministic assumption required depends on the relation's sparsity
\[
    \mu=\Pr_{y_1,\ldots,y_t\gets\zo^m}
        [(y_1,\ldots,y_t)\in R].
\]
Write $\NP[r]$ for the class of $\NP$ languages using at most $r(n)$ witness bits on inputs of length $n$. 
\begin{samepage}
\begin{theorem}[informal; see \Cref{thm:OIHF}]\label{thm:intro-oi}
    \emergencystretch=3em
    Let $r = r(n) = \omega(\log n)$. Assume subexponentially secure $\iO$ and that 
    \[
        \NP[r]\not\subseteq\mathrm{i.o.}\text{-}\coNP/\poly
    \]
    Then there is an efficiently computable family of hash functions $H:\zo^n\to\zo^m$ with the following guarantee. Fix any $\mu$-sparse $t$-output relation $R$. Then, every polynomial-size adversary finds $t$ distinct inputs $(x_1, \hdots, x_t)$ whose outputs satisfy $(H(x_1), \hdots, H(x_t))\in R$ with probability at most
    \[
        O(\mu\cdot4^{tr}).
    \]
    For uniform polynomial-time adversaries, the same guarantee holds with $\coAM$ in place of $\coNP/\poly$.
\end{theorem}
\end{samepage}
\noindent In particular, note that if $r(n) = n^{\Omega(1)}$ then the assumption simplifies to $\mathsf{NP}\not\subseteq\mathrm{i.o.}\text{-}\coNP/\poly$. 

We highlight two useful parameter regimes for this theorem. For any negligible sparsity $\mu>0$ and constant arity $t$, one can choose
\[
    r = \frac{\log_2(1/\mu)}{4t},
\]
so that $4^{tr}\leq 1/\sqrt{\mu}$ and the theorem gives negligible success probability $O(\sqrt{\mu})$. For superconstant $t$, the same choice is possible whenever $\log(1/\mu)=\omega(t\log n)$. This means we can instantiate the theorem to cover essentially any valid sparsity regime under an appropriate assumption. In fact, the parameters appearing in this theorem are essentially tight in the following sense: Zhandry~\cite{C:Zhandry16} observed that output intractability for arbitrary negligible sparsities \emph{implies} that $\NP[\omega(\log n)] \not\subseteq \mathrm{i.o.}\text{-}\mathsf{BPP}$, and our theorem shows that (along with cryptographic assumptions) the \emph{non-deterministic} version of this assumption suffices.

Finally, for inverse-subexponential sparsity $\mu = 2^{-n^\delta}$, we can obtain a bound within a factor of $2^{n^\epsilon}$ of $\mu$ by setting $r=n^{\epsilon/2}$. 
We refer the reader to \Cref{sec:output-intractability,par:oihf-nonuniform} for more details.

We remark that \cref{thm:intro-oi} could also be derived from a quantitative variant of \cref{thm:intro-owpf} by invoking the results of \cite{FOCS:HolLom18}. We choose the current presentation for three reasons: (1) we give a more straightforward/direct proof of \cref{thm:intro-oi}, (2) our proof of \cref{thm:intro-owpf} most naturally goes through \cref{thm:intro-oi} (see \cref{sec:oihf-extensions}), and (3) our proof gives uniform hardness under a weaker assumption.

\subsection{Related Work}
We briefly discuss two related complexity-theoretic works on quantitative computational hardness and hardness amplification.  

First, as already mentioned, Paturi and Pudl\'ak~\cite{STOC:PatPud10} introduced a variant of near-optimal hardness and showed that (search-)Circuit-SAT is quantitatively hard in the low probability regime ($2^{-(1-o(1))n}$) under a strong but \emph{quantitatively weaker-looking} assumption that Circuit-SAT has no $2^{n^{1-o(1)}}$-time algorithm. This already suggests that the low-probability and large-time regimes are not \emph{equivalent}; in this paper, we work with far (quantitatively) weaker assumptions in turn. 

Second, an interesting work of Drucker~\cite{FOCS:Drucker13} showed how nondeterministic hardness can help with proving strong direct product theorems. For a Boolean function family $f$ outside $\NP/\poly\cap\coNP/\poly$, Drucker gives infinitely-often worst-case success bounds of $2^{-\Omega(t)}$ for computing $f^{\otimes t}$. Our setting of $\NP$ search problems (and one-way functions) is incomparable to that of computing Boolean functions; Drucker highlights our setting as an important open problem. In addition, we seek optimal constants (and even better) in the exponent of our direct product hardness. 

Drucker also showed that $\NP\not\subseteq\coNP/\poly$ implies infinitely-often worst-case formula-SAT search success bounds of $2^{-N^\gamma}$ for every constant $0<\gamma<1$, where $N$ is the formula description length (much larger than $n$). These are additional instances of non-deterministic hardness implying hardness results in a low success probability regime.

\section{Technical Overview}
\label{sec:technical-overview}

In this section, we describe the proof of our near-optimal OWF result, \cref{thm:intro-owf}, which contains the main ideas behind our whole set of results. We focus on the case of length-preserving OWFs, so our candidate is an obfuscated puncturable PRF $H=\iO(F):\zo^n\to\zo^n$. We show how an inverter with success probability $\gg 2^{-n}$ gives an efficient procedure for certifying unsatisfiability of SAT instances. The full proof appears in \cref{sec:owf}.

First we make a simplification that holds without loss of generality: rather than being given an image $H(x)$ for a random $x$ and being asked to find a valid inverse, suppose that the adversary is given a \emph{uniformly random} string $y \gets \{0,1\}^n$. By the approximate regularity of the function $H$, these two output distributions multiplicatively approximate each other and thus we can work with either one up to small multiplicative loss in inversion probability. 

Our proof then broadly proceeds in two steps. Suppose that a polynomial-time adversary $A$ inverts a random $y$ with probability significantly larger than $2^{-n}$. Then, 

\begin{itemize}
    \item We convert $A$ into an adversary $A'(C, y)$ that takes a circuit $C$ and string $y$ as input, returns a string $x$, and satisfies several extremely nice properties:
    \begin{enumerate}
        \item It still successfully inverts $y$ under $C$ when $C$ is an obfuscated PRF.
        \item It has computationally indistinguishable behavior on functionally equivalent circuits (this can be guaranteed by $\iO$), and
        \item Conditioned on a non-bot output, $A'(C, y)$ (approximately) \emph{samples} a uniformly random preimage of $y$ under $C$. 
    \end{enumerate}

    \item We use $A'$ to certify unsatisfiability. Given a $\SAT$ instance $\varphi$, we construct $C$ so that satisfying assignments create many additional preimages of $y$, making $A'(C,y)$ much less likely to return a preimage that does not encode a satisfying assignment. Certifying this probability gap using the Goldwasser-Sipser protocol yields $\NP \subseteq \mathrm{i.o.}\text{-}\coNP/\poly$.
\end{itemize}

\noindent We begin by explaining the second step. 

\paragraph{A perfect preimage sampler.}
As outlined above, suppose we are given a particularly nice inverter $A(C,y)$: 
\begin{itemize}
    \item It either outputs a preimage of $y$ under $C$ or it outputs $\bot$ (this is without loss of generality)
    \item For $C \gets H$, and uniform $y$, it succeeds with probability at least $\epsilon$. 
    \item On \emph{any} circuit $C$, its output distribution depends only on the function computed by $C$ (not its implementation), and
    \item On any $(C,y)$, it either outputs $\bot$ or samples a uniformly random preimage of $y$ under $C$. 
\end{itemize}
To be clear, the algorithm may fail even when preimages exist, and its success probability may depend on the function computed by $C$ and may depend on $y$. We refer to this as a ``perfect preimage sampler,'' although it does not always succeed.  

\paragraph{Embedding a $\mathsf{SAT}$ refutation problem.}
Let $\varphi$ be any SAT formula on $n$ variables. Our goal is to use the preimage sampler $A$ to \emph{certify} that $\varphi$ is unsatisfiable. 

To do this, given a sampled function $H$ and a random string $y\gets\zo^n$, we embed $\varphi$ in a circuit $C$ that maps satisfying assignments to $y$ and agrees with $H$ elsewhere. We then study the probability that $A(C,y)$ successfully inverts $y$ \emph{without returning a satisfying assignment}. Formally, we define
\[
    C(x)=C_{\varphi,y}(x)=
    \begin{cases}
        y,&\varphi(x)=1,\\
        H(x),&\varphi(x)=0.
    \end{cases}
\]
Let $E$ be the event that $A(C,y)$ returns an $x$ with $C(x)=y$ and $\varphi(x)=0$. If there is a \emph{multiplicative gap} in the probability of $E$ between the case of unsatisfiable $\varphi$ and satisfiable $\varphi$ (with unsatisfiable more likely), then this gives a SAT refutation algorithm via the Goldwasser-Sipser protocol~\cite{DBLP:journals/acr/GoldwasserS89}.

\paragraph{Key idea: flood $C$ with preimages in the satisfiable case.}

If $\varphi$ is unsatisfiable, then $C$ computes exactly $H$, so the    ``functional invariance'' property of $A$ implies that $\Pr[E]\geq\epsilon$. To understand the satisfiable case, we use the fact that \emph{conditioned on successful inversion}, the output preimage of $A'$ is uniform within the set of all preimages of $y$. Thus, it suffices to count:

\begin{itemize}
    \item The number of preimages of $y$ under $H$, and
    \item The number of satisfying assignments to $\varphi$. 
\end{itemize}
If the latter is larger than the former by a factor of greater than $1/\epsilon$, then we can conclude that $\Pr[E] \ll \epsilon$ and we have our gap!

To execute on this, we upper bound the former using the approximate regularity of $H$ (since $H$ is a PRF). For example, we can assume that there are at most $\poly(n)$ such preimages. 

For the latter, we choose special $\varphi$ using a \emph{smaller} SAT formula $\psi$ on $r=n^\delta$ variables, for a small constant $\delta>0$, by setting $\varphi(x_1,\ldots,x_n)=\psi(x_1,\ldots,x_r)$. The two formulas are satisfiable in exactly the same cases, but each satisfying assignment of $\psi$ extends to $2^{n-r}$ satisfying assignments of $\varphi$. Thus, such $\varphi$ always have at least $2^{n-r}$ satisfying assignments when they are satisfiable. We conclude that
\[
    \varphi\in\UNSAT\ \Longrightarrow\ \Pr[E]\geq\epsilon,
    \qquad
    \varphi\in\SAT\ \Longrightarrow\ \Pr[E]\leq \poly(n) \cdot 2^{r-n}.
\]
This is why our proof is able to establish quantitative security of up to $2^{-n + n^\delta}$ using the assumption $\NP \not\subseteq \mathrm{i.o.}\text{-}\coNP/\poly$; given how we define $\varphi$, the assumption exactly boils down to the co-nondeterministic hardness of $\NP[r]$. 

\paragraph{Reducing to the case of a ``nice'' adversary.}
Our goal now is to show that, using the security of our $\iO$ and puncturable PRF, we can convert an arbitrary adversary $A$ into a ``nicer'' adversary $A'$. Recall that $A'$ has the following properties:

\begin{enumerate}
    \item It either outputs a preimage of $y$ under $C$ or it outputs $\bot$ (this is without loss of generality)
    \item For $C \gets H$, and uniform $y$, it succeeds with probability at least $\epsilon$. 
    \item On \emph{any} circuit $C$, its output distribution depends only on the function computed by $C$ (not its implementation), and
    \item On any $(C,y)$, it either outputs $\bot$ or samples a uniformly random preimage of $y$ under $C$. 
\end{enumerate}
At a high level, our strategy is to consider the adversary $A'(C, y)$ that acts as follows:
\begin{itemize}
    \item Sample a pseudorandom permutation $\pi: \zo^n \to \zo^n$.
    \item Compute $x = A(\iO(C \circ \pi), y)$.
    \item If $y = C \circ \pi (x)$, then output $\pi(x)$.
    \item Otherwise, output $\bot$.
\end{itemize}

By construction, $A'$ will satisfy (1). The security of the $\iO$ will guarantee (3). 

For (2), the idea is to use $\iO$ security and a puncturing argument to show that $\iO(C \circ \pi) \approx \iO(C)$. As a result, the probability that $A'(C, y)$ inverts is roughly the same as the probability $A(C,y)$ inverts on a uniformly random string $y$. %

For (4), the intuition is that precomposing $C$ with $\pi$ randomly shuffles all the preimages of $y$ under $C$. As a result, $A'$ cannot distinguish between any pair of pre-images of $y$, which means $A'$ must (approximately) sample a uniformly random preimage of $y$ conditioned on not outputting $\bot$. We formalize this with a puncturing argument, taking one of two approaches:

\begin{itemize}
    \item In \cref{sec:owp}, we use the \emph{output permutable PRPs} of Shmueli and Zhandry~\cite{C:ShmZha25}, which support ``puncturing-like'' arguments enabling us to show that any pair of preimages are nearly equally likely to be output by $A'$.
    \item In \cref{sec:owf_full_analysis} we use a simpler puncturing argument where $\pi$ is instead a puncturable PRF mapping $\{0,1\}^n \rightarrow \{0,1\}^{10n}$ and the ``outer PRF'' $H$ is redefined to map from $\{0,1\}^{10n}\rightarrow \{0,1\}^n$.
\end{itemize}

%

%

%
%
%
%
%
%
%

%
%
%
%
%
%
%

%

%

%

%

%

%

%

%

%

%

%

%

%% file: 2-prelim.tex
\section{Preliminaries}
\label{sec:preliminaries}
\paragraph{Notations.}
We use base-2 logarithm throughout the paper. For a positive integer $q$, denote 
$[q]=\{1,\ldots,q\}$. We write $x\gets D$ for sampling from a distribution $D$,
and $x\gets S$ for uniform sampling from a finite set $S$.
For a function $f$ with domain $D$ and a tuple $\ary x=(x_1,\ldots,x_t)\in D^t$,
write $f(\ary x)=(f(x_1),\ldots,f(x_t))$.
We use
\[
    \im(f)=\{f(x):x\in D\},\qquad
    f^{-1}(y)=\{x\in D:f(x)=y\},\qquad
    \deg{f}{y}=|f^{-1}(y)|,
\]
for image of $f$, pre-image and degree of $y$. 
Thus $f^{-1}(y)=\emptyset$ when $y\notin\im(f)$. For $x\in D$, the degree of $x$ is $\deg{f}{f(x)}$. For tuples, 
$f^{-1}(\ary y)=\prod_{i=1}^t f^{-1}(y_i)$. 

We use PPT as shorthand for probabilistic
polynomial time. For two complexity classes $\cA$ and $\cB$, we use $\cA\subseteq_\inof \cB$ to denote that for every $L\in \cA$, there exists a reduction that works on every instance at infinitely many  input lengths $n$. 

\paragraph{Statistical distance.}
For distributions $D_0,D_1$ on a common finite set $\Omega$, their statistical
distance is
\[
    \Delta(D_0,D_1)
    =\frac12\sum_{z\in\Omega}
      \bigl|\Pr[D_0=z]-\Pr[D_1=z]\bigr|.
\]
We say they at most $\epsilon$-far if $\Delta(D_0,D_1)\le\epsilon$.

\paragraph{$\epsilon$-security. }We use $\lambda$ for the security parameter of a cryptographic primitive. We say that a cryptographic primitive is \emph{$\epsilon $-secure} for some function $\epsilon= \epsilon(\lambda)$, if any PPT adversary has at most $\poly(\epsilon)$ advantage for any sufficiently large $\lambda\in\N$. We say that a primitive is \emph{sub-exponentially secure} if there exists a constant $\delta>0$ such that the primitive is $2^{-\lambda^\delta}$-secure.

\subsection{Set Lower Bound Protocol}
\begin{definition}[Non-Deterministic Multiplicative Circuit Approximation Probability Problem]\label{def:nmCAPP}
$\nCAPP$ is the following problem:
\begin{itemize}
    \item \textbf{Given:} a non-deterministic circuit $C: \zo^n \to \zo^w \to \zo$, a $\beta \in [2^n]$ and an $\frac{1}{\epsilon} \in \mathbb{N}$
    \item \textbf{Accept:} if $\Pr_x[C(x) = 1] \geq (1+\epsilon) \frac{\beta}{2^n}$.
    \item \textbf{Reject:} if $\Pr_x[C(x) = 1] < \frac{\beta}{2^n}$.
\end{itemize}
\end{definition}

Goldwasser and Sipser~\cite{DBLP:journals/acr/GoldwasserS89} showed $\nCAPP$ can be solved by an efficient Arthur-Merlin protocol with proof length and verification time $\epsilon^{-2}\poly(n)$. %

\begin{theorem}[Set lower-bound protocol~\cite{DBLP:journals/acr/GoldwasserS89}]
\label{thm: improved GS}
There is an Arthur-Merlin protocol for $\nCAPP$ that runs in time $\epsilon^{-2}\cdot \poly(n)\cdot |C|$. 
\end{theorem}

\subsection{Collision Resistant Hash Functions}
\begin{definition}[Collision-resistant hash functions]
\label[definition]{def:crhf}
A family of compressing functions $\cH=\{f_k:\zo^n\to\zo^m\}$ where $m<n$ is an 
$\epsilon$-secure collision resistant hash function, if for every PPT (resp. polynomial-size) adversary $A$, 
\[
    \Pr_{\substack{f\gets\cH\\(x_0,x_1)\gets A(f)}}
    \bigl[x_0\ne x_1
          \ \land\ f(x_0)=f(x_1)\bigr]\le\poly(\epsilon).
\]
\end{definition}

We will only consider constructing CRHF that that compresses by one bit, since this implies compressing many bits by \cite{C:Damgard89b}. 
\subsection{Indistinguishability Obfuscation}

\begin{definition}[Indistinguishability obfuscation]
\label[definition]{def:io}
A PPT algorithm $\iO$ is an \emph{indistinguishability obfuscator} for circuits if the following conditions hold: 
\begin{itemize}
    \item Correctness: For every $\secp\in\mathbb{N}$ and every polynomial-size circuit $C$, $C$ and $\iO(C)$ are functionally equivalent.
    \item Indistinguishability: $\iO$ is $\epsilon$-secure against if for any pair of functionally equivalent polynomial-size circuits $C_0, C_1$, for every PPT (resp. polynomial-size) distinguisher \[\left|\Pr[D(\iO(C_0))=1] - \Pr[D(\iO(C_1)) = 1]\right|\le \poly(\epsilon). 
    \]
\end{itemize}
\end{definition}

We use the following lemma which states that obfuscations of two puncturable PRFs are indistinguishable, assuming sub-exponential security of both primitives. 
\begin{lemma}[{Canetti-Chen-Reyzin~\cite[Lemma 4.5]{DBLP:conf/tcc/CanettiCR16}}]\label[lemma]{lemma: PRF family doesn't matter after iO}
Let $F, G: \zo^n \to \zo^m$ be sub-exponentially secure puncturable PRFs. Let $\iO$ be a sub-exponentially secure indistinguishability obfuscator. Then $\iO(F)$ and $\iO(G)$ are $\poly(n) \cdot 2^n \cdot 2^{-\lambda^{\Omega(1)}}$ computationally indistinguishable.
\end{lemma}

\paragraph{Puncturable PRF from iO and $\NP\not\subseteq_\inof \coNP$, with sub-exponential security.}The zero-circuit construction of \cite[Theorem 4.1]{TCC:GolRot07} is used in 
\cite[Observation 2.1]{FOCS:KMNPRY14} to show that assuming $\NP\not\subseteq_\inof {\sf coRP}$ and the existence of iO,  the following function 
$$f(x) = \iO(Z_n; x)$$
is a OWF, where $Z_n$ is an constant, zero circuit with $n$-bit input, and $x$ is the randomness of the indistinguishability obfuscator $\iO$. Their argument assumes polynomial security for $\iO$, and obtains polynomial security for $f$. 
We are interested in sub-exponential security of both primitives. To this end, we observe that a slight modification on \cite[Theorem 4.1]{TCC:GolRot07} shows sub-exponentially secure OWF exists, assuming sub-exponentially secure iO and $\coNP\not\subseteq_\inof \NP$. 

\begin{lemma}\label[lemma]{lem:pprf_from_NPvscoNP}
    Assuming $\coNP\not\subseteq_\inof \NP$ and the existence of a sub-exponentially secure indistinguishability obfuscation, there exists a sub-exponentially secure puncturable PRF. 
\end{lemma}

\begin{proof}
    Suppose $\iO$ is an indistinguishability obfuscation scheme with security $\epsilon_{\iO}$ against PPT adversaries. Let $\varphi:\zo^n\rightarrow \zo$ be any circuit-SAT instance with $n$-bit input and circuit size $|Z_n|$. Let $A$ be any adversary breaking the one-wayness of $f$ with probability $p$, for 
    \[
    f(x):=\iO(Z_n; x)
    \]
    defined as above. 
    Consider the probability of the following event:
    \[
    q=\Pr[r'\gets A(f, \iO(\varphi;r)),f(r') = \iO(\varphi;r)]. 
    \]
    If $\varphi\in \UNSAT$, then $Z_n$ and $\varphi$ are functionally equivalent. By the security of $\iO$, switch $\iO(\varphi; r)$ to $\iO(Z_n;r)$ incurs a loss of at most $\epsilon_{\iO}$, so
    \[
    q\ge p-\epsilon_{\iO}. 
    \]
    In particular, there exists $(r,r')$ such that $\iO(\varphi; r) = f(r')$. 
    On the other hand, if $\varphi\in \SAT$ then by the correctness of $\iO$, there is no $(r,r')$ that $\iO(\varphi;r) = f(r')$. Hence, as long as $p>\epsilon_{\iO}$, there exists a certificate $(r,r')$ for the unsatisfiability of $\varphi$, which implies $\coNP\subseteq_{\inof}\NP$. 
In particular, if $\iO$ is sub-exponentially secure, then $f$ is a sub-exponentially secure OWF, which in turn yields a sub-exponentially secure puncturable PRF. 
\end{proof}

\subsection{Output-Permutable Pseudorandom Permutations}
The recent work of Shmueli-Zhandry \cite{C:ShmZha25} constructs output-permutable pseudorandom permutations (OP-PRP), an analogue of puncturable PRF for permutations.
\begin{definition}[Output-permutable PRP] \label{def:OP-PRP}
Let $G = \{ G_N \}_{N \in \N}$ be a collection where each $G_N$ is a set of permutations over $[N]$. An output-permutable PRP (OP-PRP) for $G$ is a tuple of algorithms $\left( \prp, \prp^{-1}, \permute, \eval, \eval^{-1} \right)$ with the following properties.
\begin{itemize}
    \item {\bf Efficient Permutations: } For any key $k\in\{0,1\}^\lambda$ and any desired ``block size'' $N$, $\prp(k,\cdot)$ is an efficiently computable permutation on $[N]$ with $\prp^{-1}(k,\cdot)$ being its efficiently computable inverse.
    
    \item {\bf Output Permuting: } $\permute\left( k, \Gamma, c \right)$ is a deterministic polynomial-time procedure which takes as input a key $k\in\{0,1\}^\lambda$, the circuit description of a permutation $\Gamma$ in $G_N$, and a bit $c$. It outputs a permuted key $k^{\Gamma,c}$. 

    \item {\bf Output Permuted Correctness: } For all $\lambda \in \N$, $k\in\{0,1\}^\lambda$, $c\in\{0,1\}$, $\Gamma\in G_N$ and $x,z\in[N]$, 
    \begin{align*}
    \eval\left( k^{\Gamma,c}, x \right) & =
    \begin{cases}
    \prp(k,x) &\text{ if } c=0
    \\
    \Gamma\left( \prp(k,x) \right) & \text{ if } c=1
    \end{cases}
    \\
    \eval^{-1}\left( k^{\Gamma,c}, z \right) & =
    \begin{cases}
    \prp^{-1}(k,z) & \text{ if } c=0
    \\
    \prp^{-1}(k,\Gamma^{-1}(z))) & \text{ if } c=1
    \end{cases}
    \end{align*}
    We call $k^{\Gamma,c}$ a permuted key.
    
    \item {\bf Security:} For any interactive polynomial-time adversary $\cA$, there exists a negligible function $\epsilon(\lambda)$ such that the following experiment with $\cA$ outputs 1 with probability at most $\frac{1}{2} + \epsilon\left( \lambda \right)$:
    \begin{itemize}
        \item
        $\cA\left( 1^\lambda \right)$ produces a block size $N$ (in binary) and the description of a permutation $\Gamma \in G_N$.
        
        \item
        The experiment chooses a random $k \gets \{0,1\}^\lambda$ and a random bit $c\in\{0,1\}$. It gives $k^{\Gamma,c}\gets\permute(k,\Gamma,c)$ to $\cA$.
        
        \item
        $\cA$ produces a guess $c'$ for $c$. The experiment outputs 1 if $c'=c$.
    \end{itemize}
\end{itemize}
\end{definition}
Shmueli-Zhandry uses the notion of `decomposable permutations' to capture the class of permutations their construction admits. For example, an arbitrary transposition is $(O(N), \poly(\log N))$-decomposable.
\begin{definition}[Decomposable permutations]\label{def:decomposable-perm}
    Let $N \in \N$, let $\Gamma$ a permutation on $[N]$ and let $T, s : \N \rightarrow \N$. We say that $\Gamma$ is $\left( T(N), s(N) \right)$-decomposable if there exists a sequence of permutations $\Gamma_0, \Gamma_1, \cdots, \Gamma_{T(N)}$ such that:
\begin{itemize}
    \item $\Gamma_0$ is the identity.
    \item $\Gamma_{T(N)} = \Gamma$.
    \item Each $\Gamma_i,\Gamma_i^{-1}$ has circuit size at most $s(N)$.
    \item For each $i$, either (1) $\Gamma_i = \Gamma_{i-1}$ or (2) there exists a $z_i \in [N]$ such that $\Gamma_i = \Gamma_{i-1} \circ (z_i\, z_{i+1})$. Here $(z_i\, z_{i+1})$ is the neighbor-swap permutation for $z_{i}$, which swaps between $z_{i}$ and $\left( z_{i} + 1 \: \text{mod } N \right)$, and acts as the identity on all other elements in $[N]$.
\end{itemize}
\end{definition}

\begin{theorem}[{\cite[Theorem 41]{C:ShmZha25}}]\label{thm:OP-PRP}
    Let $T$ be any exponential function and $p$ be any polynomial (in $\log N$). Assuming the existence of sub-exponentially secure OWFs and iO, there exists a sub-exponentially secure OP-PRP for the class of $(T,p)$-decomposable permutations. Moreover, the OP-PRP itself is $(T,p)$-decomposable. 
\end{theorem}

%% file: 3-OWF.tex
\section{Near-Optimal One Way Functions from $\iO$ and $\NP\not\subseteq_\inof\coAM$}\label{sec:owf}

\begin{theorem}\label[theorem]{thm:owf}
    For any constant $\delta>0$, there exists a family of $2^{n^{\delta}-\min\{n,m\}}$-secure one-way functions against PPT adversaries , assuming all of the following hold: 
    \begin{itemize}
        \item $\NP\not\subseteq_\inof \coAM$, and 
        \item there exists is a sub-exponentially secure indistinguishability obfuscator. 
    \end{itemize}
\end{theorem}
More explicitly, our candidate OWF family $\cH$ is an obfuscated puncturable PRF, 
\begin{equation}\label{eq:owf_candidate}
    \cH = \{\iO(F):\zo^n\rightarrow \zo^m\},
\end{equation}
using sub-exponentially secure indistinguishability obfuscator $\iO$ and puncturable PRF $F$ (sub-exponentially secure puncturable PRF exists from the assumptions we made, using \cref{lem:pprf_from_NPvscoNP}). Throughout the proof, the security parameter we use whenever running $\iO$ or building a PRF is $\lambda$, which we will eventually set to be a sufficiently large polynomial $\lambda = \poly(n,m)$. We will also pad $F$ with sufficiently many dummy gates so that the size of this obfuscated circuit matches other obfuscated circuits later in our proof. 

Note that a trivial attack on $\cH$ that given a random image $y = f(x)$ outputs a uniform random $x'\in\zo^n$ inverts $y$ with probability $2^{-\min\{n,m\}}$. We prove that $\cH$ is $2^{n^\delta-\min\{n,m\}}$-secure, which is almost the best one can hope for. 

We describe the idea of our proof. For simplicity, let's assume $m=n$ and pretend that every $f\gets\cH$ is a permutation. 
Suppose we're given an adversary $A$ breaking the one-wayness of $f$ with probability $\epsilon$.
Let's further pretend that $A$ is extremely well-behaved, so that given \emph{any} polynomial-size circuit $C$ and any target $y\in\zo^m$, it goes through the truth table of $C$, and may output $\bot$, but conditioned on not doing so, it outputs a uniformly random pre-image from $C^{-1}(y)$. We call such an adversary a `perfect pre-image sampler'. Now given any $\SAT$ formula $\varphi$ which as $n^\delta (0<\delta<1)$ input bits, let's consider the following planted function
\[
f_{\varphi,y}(x):=\begin{cases}
    y & {\rm the~first~}n^\delta{\rm~bits~of~}x{\rm~is~a~satisfying~assignment~of~}\varphi,\\
    f(x) &{\rm otherwise}
\end{cases}
\]
If $\varphi$ is unsatisfiable, then the truth table of $f_\varphi$ is the same as $f$. Otherwise, at least $2^{n-n^\delta}$ coordinates are set to $y$, each containing a satisfying assignment of $\varphi$. Let's then analyze the event $E$ where $A$ given $f_{\varphi, y}$ and $y$, inverts $y$ to a pre-image that does not contain a satisfying assignment of $\varphi$:

\begin{itemize}
    \item[-]In the case where $\varphi$ is unsatisfiable, $E$ is the same event as $A$ inverting $y$ given $(f,y)$, and when $f,y$ are both randomly sampled, the probability of $E$ is $\epsilon$.
    \item[-]On the other hand, if $\varphi$ is satisfiable, then $E$ happens only if $A$ chooses the one original pre-image $f^{-1}(y)$ other than at least $2^{n-n^\delta}$ planted pre-images, among $f^{-1}_{\varphi,y}(y)$. Because $A$ treats all pre-images equally, $E$ happens with probability at most $2^{n^\delta-n}$. 
\end{itemize}
From the analysis above, if $A$ inverts a random $f$ on a random image $y$ with probability $\epsilon\ge 2\cdot 2^{n^\delta-n}$, then there is an $\AM$ protocol certifying the unsatisfiability of $\varphi$. In more detail, let $S_\varphi$ be the set of randomness $(f,y,R_A)$ (where $R_A$ is the random tape of $A$) such that $E$ happens, then $S_\varphi$ when $\varphi$ is unsatisfiable is at least twice that when $\varphi$ is satisfiable - so the set lower bound protocol applies (\cref{thm: improved GS}). Therefore, assuming $\NP\not\subseteq_\inof \coAM$, we get the near-optimal one-wayness of $f$, against perfect pre-image samplers. In fact, an adaptation of this argument works as long as $f$ is a sub-exponentially secure PRF (which is satisfied by our construction), instead of a permutation, and $f$ need not be length-preserving, as we will see in the full proof. 

Given a general adversary $A$, the hope is if we can transform $A$ to another adversary that is approximately a perfect pre-image sampler, then we are also done. To this end, we first switch from sampling $f = \iO(F)$ to sampling $f' = \iO(G\circ H)$ where $H:\zo^n\rightarrow\zo^{10n}$, $G:\zo^{10n}\rightarrow\zo^m$ are sub-exponentially secure puncturable PRFs ($H$ is injective with an overwhelming probability, so the composition $G\circ H$ is again a puncturable PRF, and indistinguishability between $f$ and $f'$ follows from \cref{lemma: PRF family doesn't matter after iO}). Now if $A$ inverts $f'$ on $y$ and outputs $x$, $A$ should not distinguish which path $x\xrightarrow{H}z\xrightarrow{G}y$ is taken among all $z\in G^{-1}(y)$, by the puncturing property of $H$. Therefore, the intermediate string $z = H(x)$ found by $A$ should be close to uniform, and thus we find an approximate pre-image sampler for $G$. With this, we can apply the idea described above to plant many pre-images to $G$, and in turn get an $\AM$ protocol for $\UNSAT$ by examining the corresponding event. 

In the next subsection, we define perfect pre-image sampler and prove the theorem given one. After that, we show how to realize the same idea by transforming any inverter to a pre-image sampler. 

\subsection{Warm-up: certifying $\coNP$ with a perfect pre-image sampler}\label{sec:perfect_owf_sampler}
We say that a PPT algorithm $A$ is an inverter, if given a polynomial-size circuit $f$ and a string $y\in\{0,1\}^*$, it either outputs $x\in f^{-1}(y)$ or $\bot$. We say an inverter is an `ideal inverter', if \emph{conditioned on not outputting} $\bot$, it behaves as if it looks at the truth table of $f$, and outputs a uniform pre-image $x\in f^{-1}(y)$. We call such an ideal inverter a perfect pre-image sampler. 
\begin{definition}[Perfect pre-image sampler]\label[definition]{def:perfect_owf_sampler}
    An inverter is a \emph{perfect pre-image sampler} for a class of functions $\cF$, if the following conditions are met: 
    \begin{itemize}
        \item \emph{Functional equivalence:} if $f,f'\in\cF$ are functionally equivalent polynomial-size circuits, then for any $y\in\{0,1\}^*$, $A(f,y)$ and $A(f',y)$ are identically distributed. 
        \item \emph{Uniformity on pre-images: }for every $f\in\cF$ and every $y\in \im(f)$, the distribution of $A(f,y)$, conditioning on the output not being $\bot$, is the uniform distribution over $f^{-1}(y)$. 
    \end{itemize}
\end{definition}

We show that given a perfect pre-image sampler, one can certify $\UNSAT$ using an $\AM$ algorithm. 
\begin{theorem}\label{thm:optimal_owf_perfect}
Suppose a PPT algorithm $A$ is a perfect pre-image sampler for all polynomial-size circuits mapping $\{0,1\}^n$ to $\{0,1\}^m$, where $m = \poly(n)$. Suppose for infinitely many $n$, there is a polynomial-size $f:\zo^n\rightarrow \zo^m$ and a string $y^*\in\zo^m$ such that 
\begin{itemize}
    \item $f$ and $y^*$ can be constructed by uniform Turing machines, 
    \item $\Pr[A(f, y^*)$ outputs a string in $f^{-1}(y^*)]\ge 2^{-0.9m}$, and 
    \item $\deg f{y^*}\le 2\cdot 2^{n-m}$, 
\end{itemize}
    then $\coNP\subseteq \AM$ infinitely often.
\end{theorem}
Readers need not worry about whether there exists $y^*$ satisfying all three conditions. We extract (and strengthen) these properties for ease of explanation. In the full proof we will select $y^*$ randomly from $\zo^m$, and all conditions hold on average. 
\begin{proof}
Let $0<\delta<1$ be a sufficiently small constant we choose later. Fix an arbitrary $\SAT$ instance $\varphi:\zo^{n^{\delta}}\rightarrow \zo$. We will abuse the notation and denote $\varphi(x) = \varphi(x_{1\dots n^\delta})$ for every $x\in\zo^n$. 
Let's define the following planted function:
\[
f_{\varphi}(x) = \begin{cases}
    f(x) & \varphi(x) = 0, \\
    y^* & \varphi(x) = 1
\end{cases}. 
\]
When $\varphi$ is unsatisfiable, $f_{\varphi}$ is the same as $f$ everywhere. When $\varphi$ is satisfiable, then $f_{\varphi}$ plants the value $y$ at every $x$ whose first $n^\delta$ bits is a satisfying assignment of $\varphi$, and there are at least $2^{n-n^{\delta}}$ such coordinates.

We will analyze the probability of a conjunction of two events $E=E_1\land E_2$ for $x'\gets A(f_{\varphi}, y^*)$ where: 
\begin{itemize}
    \item[] $E_1$: $f_{\varphi}(x') = y^*$, i.e., $A$ successfully inverts $y^*$.
    \item[] $E_2$: $\varphi(x')=0$, i.e., $A$ finds a pre-image that does not embed a witness.  
\end{itemize}
    
    \begin{claim}\label[claim]{clm:perfect_owf_unsat}
        If $\varphi$ is unsatisfiable, $$\Pr[E] \ge   2^{-0.9m}. $$
    \end{claim}
    \begin{proof}
        When $\varphi$ is unsatisfiable, $E$ is just $E_1$ and $f_{\varphi}$ is functionally equivalent to $f$. By the first property of a perfect pre-image sampler, $A$ outputs according to the same distribution given $f$ or $f_{\varphi}$, hence
        \[
        \begin{split}
            \Pr[E] = \Pr[E_1] =\Pr[A(f,y^*) = x'\land f(x') = y^*]
        \ge 2^{-0.9m}.
        \end{split}
        \]
    \end{proof}
    \begin{claim}\label[claim]{clm:perfect_owf_sat}
        If $\varphi$ is satisfiable, $$\Pr[E]\le 2^{-0.9m}/2. $$ 
    \end{claim}
    \begin{proof}
        Note $\Pr[E]\le \Pr[E_2|E_1]$, and we will upper bound the latter probability. $E_1$ holds if $A$ outputs $x'\in f^{-1}(y^*)$, and $E_2$ holds if in addition $\varphi(x')=0$, which implies $x'$ is not a planted pre-image, so $x'\in f^{-1}(y^*)$. By the second property of a perfect pre-image sampler, $x'$ is uniform from $f_{\varphi,y}^{-1}(y)$. Therefore, 
        \[
        \begin{split}
        \Pr[E_2|E_1]  \le& \frac{\deg{f}{y^*}}{\deg{f_{\varphi, y^*}}{y^*}}\le \frac{\deg{f}{y^*}}{2^{n-n^\delta}}. 
        \end{split}
        \]
        Since $\deg{f}(y^*)\le 2\cdot 2^{n-m}$, we have
        \[
        \Pr[E]\le 2\cdot 2^{n-m}\cdot 2^{n^\delta-n} = 2^{n^\delta-m+1}\le 2^{-0.9m}/2
        \]
        for a sufficiently large $n$ and sufficiently small $\delta$. 
    \end{proof}
    Note that given $\varphi$ and the random tape of $A$, $E$ can be computed efficiently and deterministically by a uniform Turing machine.  By the two claims above, we can use \cref{thm: improved GS} to get an $\AM$ algorithm that accepts if and only if $\varphi\not\in \SAT$. This concludes $\coNP\subseteq \AM$ infinitely often. 
\end{proof}

\subsection{Full Proof of \cref{thm:owf} }\label{sec:owf_full_analysis}
We will prove that $\cH$ is a OWF family in two steps. First, we will show that $\cH$ is computationally indistinguishable from the following construction $\cH'$:
\[
\cH' = \{\iO(G\circ H): G:\zo^{N}\rightarrow \zo^m,\, H:\zo^n\rightarrow \zo^N\}
\]
where $N = 10n$, $G$ and $H$ are sub-exponentially secure puncturable PRFs with security parameter $\lambda$. Second, we will show that $\cH'$ is a OWF family. Thus, we will conclude that $\cH$ is also OWF family.\footnote{We could drop $\cH$ altogether and just show that $\cH'$ is a OWF family. This would simplify our proof a bit. However, $H'$ is a simpler construction than $H$, which we find appealing.}

We begin with this first step, and prove the following claim. 

\begin{claim}\label[claim]{clm:iO(PPRF)_indistinguishability}
    $\cH$ and $\cH'$ are 
    \[2^n \cdot 2^{-\lambda^{\Omega(1)}} \cdot \poly(n) + 2^{-8n}\]
    computationally indistinguishable.
\end{claim}
\begin{proof}
    We begin by observing that $H$ is injective except with probability at most 
    \[2^{-8n} + 2^{2n}\cdot 2^{-\lambda^{\Omega(1)}},\]
    where the first term comes from the chance that a truly random $H$ is injective (we union bound over all $2^{2n}$ possible colliding inputs) and the second term comes from the sub-exponential security of $H$. Hence, to prove the claim we can restrict to the case where $H$ is injective and only incur an $2^{-8n} + 2^{2n}\cdot2^{-\lambda^{\Omega(1)}}$ loss in the indistinguishability we get.

    We now fix an arbitrary injective $H: \zo^n \to \zo^N$ in the support of the subexponentially-secure puncturable PRF family. Observe that $G \circ H$ is itself a sub-exponentially secure puncturable PRF: 
    \begin{itemize}
        \item One can puncture $G \circ H$ at $x^*$ by puncturing $G$ at $H(x^*)$.
        \item The subexponential security of $G \circ H$ follows from the subexponential security of $G$ and the fact that $H$ is injective and computable by polynomial-sized circuits.
    \end{itemize}
    So $\iO(G \circ H)$ and $\iO(F)$ (where $F:\zo^n\rightarrow \zo^m$ is a puncturable PRF) are $2^n \cdot 2^{-\lambda^{\Omega(1)}} \cdot \poly(n)$ computationally indistinguishable by \Cref{lemma: PRF family doesn't matter after iO}. Adding back in the $2^{-8n} + 2^{2n}\cdot 2^{-\lambda^{\Omega(1)}}$ loss from assuming $H$ is injective then proves the claim.
\end{proof}

Now we can devote our proof to showing $\cH'=\{\iO(G\circ H))\}$ is a $2^{n^{3\delta}-\min\{n,m\}}$-secure OWF, for any constant $\delta>0$. Let's prove by contrapositive and start with any inverter $A^*$ for $\cH'$. The proof in the previous subsection will apply directly if $A^*$ is already a perfect pre-image sampler. Even if $A^*$ may not behave so well, we next transform $A^*$ to a pre-image sampler 
for $G$ that satisfy the conditions in \cref{def:perfect_owf_sampler} approximately: both conditions are relaxed to allow a tiny statistical error. The code for $A$ is as follows: 

\begin{center}
\begin{minipage}{0.9\textwidth}
    \textbf{The pre-image sampler} $A(g,y)$: sample the puncturable PRF $H:\zo^n\rightarrow \zo^N$. Run $A^*(\iO(g\circ H), y)\rightarrow x$, and output $H(x)$ if $g(H(x))=y$. Otherwise output $\bot$. 
\end{minipage}
\end{center}

\begin{claim}\label[claim]{clm:owf_intermediate_sampler}
Assume $A^*$ is a PPT algorithm breaking the $2^{n^{3\delta} - \min\{n,m\}}$-security of $\cH'$. Then $A$ is a PPT algorithm satisfying the following conditions: 
    \begin{itemize}
    \item \emph{Success probability: }for a randomly sampled $y\gets\zo^m$ and puncturable PRF $G$, $A(G,y)$ outputs a valid pre-image $x\in G^{-1}(y)$ with probability at least $2^{n^{2\delta}-m}$. 
    \item \emph{Functional equivalence: }if $g,g':\zo^N\rightarrow \zo^m$ are functionally equivalent polynomial-size circuits, then for any $y\in \zo^*$, $A(g,y)$ and $A(g',y)$ are at most $(2^N\cdot 2^{-\lambda^{\Omega(1)}})$-far. 
    \item \emph{Uniformity on pre-images: }for every polynomial-size circuit $g:\zo^N\rightarrow \zo^m$ and every $y\in\im(g)$, the distribution of $A(g,y)$ is at most $(2^{N}\cdot 2^{-\lambda^{\Omega(1)}})$-far from the distribution that outputs $\bot$ with probability $\Pr[A(g,y)=\bot]$ and otherwise outputs a uniform pre-image from $g^{-1}(y)$. 
\end{itemize}
\end{claim}
This claim gives us a pre-image sampler $A$ that is close to a perfect one. 
Let's first assume this claim holds, and show $\coNP\subseteq\AM$ infinitely often using a strategy similar to the proof of \cref{thm:optimal_owf_perfect}. 

Fix an arbitrary $\SAT$ instance $\varphi:\zo^{n^{\delta}}\rightarrow \zo$. We will abuse the notation and denote $\varphi(x) = \varphi(x_{1\dots n^\delta})$ for every $x\in\zo^n$. 
For any $y\in\zo^m$ and a puncturable PRF $G:\zo^N\rightarrow \zo^m$ in the support, let's define the following planted function: 
\[
G_{\varphi, y}(x) = \begin{cases}
    G(x) & \varphi(x) = 0, \\
    y & \varphi(x) = 1
\end{cases}. 
\]
Similar to the analysis of \cref{thm:optimal_owf_perfect}, when $\varphi$ is unsatisfiable, $G_{\varphi, y}$ is functionally equivalent to $G$. When $\varphi$ is satisfiable, $G_{\varphi, y}$ plants at least $2^{N-n^{\delta}}$ coordinates to output $y$, each containing a satisfying assignment of $\varphi$ in the prefix. 

We will analyze the probability of a conjunction of two events $E=E_1\land E_2$ for $x\gets A(G_{\varphi, y}, y)$ where: 
\begin{itemize}
    \item[] $E_1$: $G_{\varphi, y}(x) = y$, i.e., $A$ successfully inverts $y$.
    \item[] $E_2$: $\varphi(x)=0$, i.e., $A$ finds a pre-image that does not embed a witness.  
\end{itemize}

\begin{claim}\label[claim]{clm:owf_unsat}
        If $\varphi$ is unsatisfiable, $$\Pr_{G,y}[E] \ge 2^{n^{2\delta}-m} - 2^N\cdot \subexpnegl. $$
\end{claim}
\begin{proof}
    When $\varphi$ is unsatisfiable, $E$ is just $E_1$ and $G_{\varphi, y}$ is functionally equivalent to $G$. By the success probability and functional equivalence properties of $A$, 
    \[
    \begin{split}
        \Pr_{G,y}[E] = \Pr_{G,y}[E_1] \ge & \Pr_{G,y}[A(G,y) = x\land G(x) = y] - 2^N\cdot \subexpnegl
        \ge 2^{n^{2\delta} - m} - 2^N\cdot \subexpnegl.
    \end{split}
    \]
\end{proof}

\begin{claim}\label[claim]{clm:owf_sat}
    If $\varphi$ is satisfiable, $$\Pr_{G,y}[E]\le 2^{n^{2\delta}-m}/2. $$ 
\end{claim}
\begin{proof}
    Fix any $G,y$. Note that $E_1$ holds if $x\gets A(G_{\varphi, y}, y)$ belongs to $G^{-1}_{\varphi, y}(y)$, and $E_2$ holds if additionally $\varphi(x) = 0$, i.e., $x$ is an original pre-image in $G^{-1}(y)$. If $A$ returned a uniform pre-image whenever it succeeds, then the probability of $E$ could be upper bounded by 
    \[
    \frac{\deg{G}{y}}{\deg{G_{\varphi, y}}{y}}\le 2^{n^\delta-N}\cdot\deg{G}{y}. 
    \]
    By Claim~\ref{clm:owf_intermediate_sampler}, allowing failure and accounting for the statistical error gives
    \[
    \Pr[E\mid G,y] \le 2^{n^\delta-N} \cdot \deg{G}{y}+ 2^N\cdot \subexpnegl. 
    \]
    For any function $G$, we have $$\E_y\left[\deg Gy\right] = 2^{N-m},  $$ 
    since $y$ is random from $\zo^m$.
    Hence, averaging over $G,y$,
    \[
    \Pr_{G,y}[E]\le 2^{n^\delta -N}\cdot 2^{N-m}+ 2^N\cdot \subexpnegl=2^{n^\delta-m} + 2^N\cdot \subexpnegl.
    \]
    For sufficiently large polynomial $\lambda$, we have 
    \[
    \Pr[E]\le2^{n^{2\delta}-m} /2.
    \]
\end{proof}
Given $\varphi$, the randomness for sampling $G,y$, and the random tape of $A$, $E$ can be computed by efficiently and deterministically by a uniform Turing machine. By Claim~\ref{clm:owf_unsat} and Claim~\ref{clm:owf_sat},  we can use  \cref{thm: improved GS} to get an $\AM$ algorithm certifying $\varphi\not\in \SAT$, and therefore $\coNP\subseteq \AM$ infinitely often. 

It remains to prove Claim~\ref{clm:owf_intermediate_sampler} saying $A$ is approximate pre-image sampler that successfully samples with high enough probability. 

\begin{proof}[Proof of Claim~\ref{clm:owf_intermediate_sampler}]
We first lower bound the success probability of $A$. Since $A$ samples $\iO$ and $H$ in the same way as $\cH'$, we have
\[
\Pr_{G,y\gets\zo^m}[x'\gets A(G, y), G(x')=y]=\Pr_{f\gets\cH', y\gets\zo^m}[x'\gets A^*(f, y) , f(x') = y], 
\]
the latter being the success probability of $A^*$ inverting a random $y$ (instead of a random $f(x)$). We show that hardness of inverting a random $y$ implies the standard notion of one-wayness, if the one-way function is additionally a PRF (our construction satisfies this). 
\begin{lemma}\label[lemma]{lem:invert_random_y}
    Suppose $A$ is any efficient algorithm and $\cH=\{f:\zo^n\rightarrow\zo^m\}$ is a sub-exponentially secure PRF, with a sufficiently large $\secp = \poly(n,m)$. If 
    \[
    \Pr_{f\gets\cH, x\gets\{0,1\}^n}[A(f,f(x)) = x'\land f(x') = f(x)]\ge \epsilon, 
    \]
    then 
    \[
    \Pr_{f\gets\cH, y\gets\{0,1\}^m}[A(f,y) = x'\land f(x') = y]\ge \frac{2^{\min\{n,m\}-m}}{nm}\epsilon-2^{-\Omega(nm)}. 
    \]
\end{lemma}
\begin{proof}
    Let ${\sf Inv}_{A(f,y)}$ denote the probability that $A(f,y)$ outputs a string in $f^{-1}(y)$. Then 
    \begin{equation}\label{eq:1}
        \begin{split}
    \epsilon\le&\Pr_{f\gets\cH, x\gets\{0,1\}^n}[A(f,f(x)) = x'\land f(x') = f(x)]\\
    = &\E_{f\gets\cH}\left[\sum_{y\in \zo^m}{\sf Inv}_{A(f,y)}\cdot \Pr_{x\gets\zo^n}\left[f(x) = y\right]\right]\\
    =&\E_{f\gets\cH}\left[\sum_{y\in \zo^m}{\sf Inv}_{A(f,y)}\cdot 2^{-n}\cdot |f^{-1}(y)|\right]\\
    \le&  2^{m-n}\cdot \E_{f\gets\cH, y\gets\{0,1\}^m}\left[{\sf Inv}_{A(f,y)}\cdot \max_y\{ |f^{-1}(y)|\}\right]\\
    \end{split}
    \end{equation}
    
    Let $R:\zo^n\rightarrow \zo^m$ be a random function. We show that 
    $$\Pr_R[\max_y\{|R^{-1}(y)|\}\ge nm\cdot\max\{1,2^{n-m}\}]\le 2^{-\Omega(nm)}.$$
    We adapt the proof of  \cite[Proposition 1]{schultegeers2022ballsbinssimple} for upper bounding the max load of $M$ balls in $N$ bins. Indeed, let $t:=nm\cdot\max\{1,2^{n-m}\}$, by a union bound, 
    \[
    \begin{split}
        \Pr_R[\max_y\{|R^{-1}(y)|\}\ge t]=& \Pr_R\left[\exists y\exists{\rm distinct~}x_1,\dots,x_t{\rm~s.t.~}R(x_1) = \dots=R(x_t)=y\right]\\
        \le& \binom{2^n}{t}\cdot 2^{-(t-1)m}. 
    \end{split}
    \]
    By Stirling's approximation, $\binom{2^n}{t}\le\left({\rm e}{2^n}/t\right)^t$, so 
    \[
    \begin{split}
        \Pr_R[\max_y\{|R^{-1}(y)|\}\ge nm\cdot\max\{1,2^{n-m}\}]
        \le& \left(\frac{{\rm e}2^{n}}{t}\right)\cdot \left(\frac{{\rm e}2^{n-m}}{t}\right)^{t-1}. 
    \end{split}
    \]
    Since $t\ge nm\cdot 2^{n-m}$, we have $\frac{{\rm e}2^{n-m}}{t}\le {\rm e}/(nm)<1/2$ for sufficiently large $n$. Moreover $t\ge nm$, so 
    $$\Pr_R[\max_y\{|R^{-1}(y)|\}\ge nm\cdot\max\{1,2^{n-m}\}]\le {\rm e}2^n({\rm e}/(nm))^{nm-1} \le 2^{-\Omega(nm)}.$$

    To obtain the same bound for $f$, consider the following polynomial-time test: sample $k=\lfloor nm/2\rfloor$ independent uniform inputs and accept if they are distinct and all their outputs agree. If $t>2^n$, the max-load event is empty. Otherwise, any function with a pre-image set of size at least $t$ passes the test with probability at least $(t/2^{n+1})^k$, since $t\ge 2k$. A random function passes with probability at most $2^{-(k-1)m}$. By the sub-exponential security of $f$, 
    \[
    \Pr_f[\max_y\{|f^{-1}(y)|\}\ge t]\le 2^m\left(\frac{2}{nm}\right)^k+2^{O(n^2m)}\cdot\subexpnegl\le 2^{-\Omega(nm)}
    \]
    for a sufficiently large $\lambda = \poly(n,m)$. Splitting off functions whose max load is at least $t$ before applying the bound in \cref{eq:1} gives
    \[
    \begin{split}
        \epsilon\le & 2^{m-n}\cdot \E_{f\gets\cH, y\gets\{0,1\}^m}\left[{\sf Inv}_{A(f,y)}\cdot nm\cdot \max\{1,2^{n-m}\}\right]\\
        &\quad {}+ \Pr_f[\max_y\{|f^{-1}(y)|\}\ge nm\cdot\max\{1,2^{n-m}\}]\\
        =& nm\cdot  \max\{2^{m-n},1\}\cdot \E_{f\gets\cH, y\gets\{0,1\}^m}\left[{\sf Inv}_{A(f,y)}\right] +\Pr_f[\max_y\{|f^{-1}(y)|\}\ge nm\cdot\max\{1,2^{n-m}\}]\\
        \le &  nm\cdot  \max\{2^{m-n},1\}\cdot \E_{f\gets\cH, y\gets\{0,1\}^m}\left[{\sf Inv}_{A(f,y)}\right] +2^{-\Omega(nm)}. 
    \end{split}
    \]
    Hence, 
    \[
    \begin{split}
        \E_{f\gets\cH, y\gets\{0,1\}^m}\left[{\sf Inv}_{A(f,y)}\right] \ge& \frac{1}{nm\cdot \max\{2^{m-n},1\}} (\epsilon-2^{-\Omega(nm)})\ge  \frac{2^{\min\{n,m\}-m}}{nm}\epsilon-2^{-\Omega(nm)}. 
    \end{split}
    \]
\end{proof}

For $f\gets\cH'$, the same test samples $H$, queries $G$ at the sampled $H(x_i)$, and additionally checks that these intermediate values are distinct. The preceding argument bounds the probability that $G\circ H$ has max load at least $t$ and $H$ is injective by $2^{-\Omega(nm)}$. Write $\beta=\Pr[H\text{ is not injective}]\le 2^{-8n}+2^{2n}\cdot\subexpnegl$. The good/bad decomposition in \cref{lem:invert_random_y} therefore gives
\begin{equation*}
   \begin{split}
    \Pr_{f\gets\cH', y\gets\zo^m}[A^*(f, y) = x', f(x') = y]\ge & \frac{2^{\min\{n,m\}-m}}{nm}\left(2^{n^{3\delta} - \min\{n,m\}}-\beta-2^{-\Omega(nm)}\right)\\
    \ge & {2^{n^{2\delta}-m}}. 
\end{split} 
\end{equation*}
And hence the first condition is met. 

For the second condition, functional equivalence, note that if $g,g'$ are functionally equivalent, then $\iO(g\circ H)$ and $\iO(g'\circ H)$ are computationally indistinguishable. By the (non-uniform) sub-exponential security of $\iO$, for any $y\in \zo^m$, any $z\in\zo^N$, 
\[
\left|\Pr[A(g,y) = z] - \Pr[A(g',y)=z]\right|\le 2^{-\lambda^{\Omega(1)}}, 
\]
so $A(g,y)$ and $A(g',z)$ are at most $(2^N\cdot 2^{-\lambda^{\Omega(1)}})$-far. 

For the third condition, we will show that for any $z_1,z_2\in g^{-1}(y)$, 
\[
\Pr[A(g,y) = z_1] - \Pr[A(g,y) = z_2]\le 2^{-\lambda^{\Omega(1)}}, 
\]
or equivalently, 
\begin{equation}\label{eq:2}
\Pr[x\gets A^*(\iO(g\circ H),y), H(x) = z_1] - \Pr[x\gets A^*(\iO(g\circ H),y), H(x) = z_2]\le 2^{-\lambda^{\Omega(1)}}. 
\end{equation}
We prove this by constructing a sequence of hybrids. 
\begin{itemize}
    \item \Hyb{1}: sample the puncturable PRF $H$, run $x\gets A^*(\iO(g\circ H),y)$, and win if $H(x) = z_1$. The winning probability is the first term of \cref{eq:2}. 
    \item \Hyb{2}: replace $H$ with $\tau\circ H$ in $\Hyb{1}$, where $\tau$ is the permutation over $\zo^N$ that only swaps $z_1$ and $z_2$. The winning condition changes to $\tau\circ H(x) = z_1$. 
    
    To bound the change in winning probability, fix a possible output $a\in\zo^n$ of $A^*$. Puncture $H$ at $a$ and use $\iO$ to hardcode the value of the composed function at $a$. Punctured-PRF security lets us replace $H(a)$ by an independent uniform $U\gets\zo^N$, both in this hardcoded value and in the winning condition. Since $g\circ\tau=g$, in both experiments the circuit can be written to output $g(U)$ at $a$ and $g(H_{\ne a}(x))$ elsewhere. The winning tests are now $U=z_1$ and $\tau(U)=z_1$, respectively. The probabilities of returning $a$ and winning are equal, since $g(z_1)=g(z_2)$ and $U$ is uniform. Reversing these changes and summing over $a$ incurs a loss of $O(2^n)\cdot\subexpnegl$, which is again $\subexpnegl$ for sufficiently large polynomial $\lambda$.
    \item \Hyb{3}: Change the winning condition of \Hyb{2} from $\tau\circ H(x) = z_1$ to $H(x) = z_2$, and keep everything else the same. Observe that the two conditions are equivalent. 
    \item \Hyb{4}: instead of running $x\gets A^*(\iO(g\circ\tau\circ H), y)$, run $x\gets A^*(\iO(g\circ H),y)$, and keep everything else the same. The winning probability is the second term of \cref{eq:2}. 

    Note that because $z_1,z_2\in g^{-1}(y)$, $g$ and $g\circ \tau $ are functionally equivalent, and the indistinguishability of \Hyb3 and \Hyb4 follows from the security of $\iO$. 
\end{itemize}
Hence we proved \cref{eq:2}. Write $D=|g^{-1}(y)|$ and $q=\Pr[A(g,y)\ne\bot]$. Averaging the point-probability bounds gives $|\Pr[A(g,y)=z]-q/D|\le\subexpnegl$ for every $z\in g^{-1}(y)$. It follows that the statistical distance from the distribution that outputs $\bot$ with probability $1-q$ and otherwise a uniform pre-image is at most $$D\cdot \subexpnegl\le 2^N\cdot \subexpnegl. $$
\end{proof}

%% file: 4-OWP.tex
\subsection{Near-optimal Trapdoor One-Way Permutations from permutable PRPs}\label{sec:owp}
The recent work of Shmueli-Zhandry \cite{C:ShmZha25} constructs output-permutable pseudorandom permutations (OP-PRP), an analogue of puncturable PRF for permutations. Using this OP-PRP to substitute the puncturable PRF, we can upgrade \cref{thm:owf} to give a near-optimal trapdoor one-way permutation. 
\begin{theorem}\label{thm:owp}
    For any constant $\delta>0$, there exists a family of $2^{n^\delta-n}$-secure trapdoor one-way permutations against PPT adversaries, assuming all of the following hold: 
    \begin{itemize}
        \item $\NP\not\subseteq_\inof\coAM$, and 
        \item there exists a sub-exponentially secure indistinguishability obfuscator. 
    \end{itemize}
\end{theorem}
Assuming sub-exponentially secure iO and $\NP\not\subseteq_{\inof}\coAM$, puncturable PRF exists (\cref{lem:pprf_from_NPvscoNP}). Under these assumptions,  \cite{C:ShmZha25} constructs a sub-exponentially secure OP-PRP $(\PRP, \PRP^{-1}, $ $\permute, \Eval, \Eval^{-1})$ for the class of $(T,p)$-decomposable permutations, for any fixed exponential function $T$ and polynomial $p$ (\cref{thm:OP-PRP}). Substituting puncturable PRF in \cref{thm:owf} by this OP-PRP, our candidate OWP will be 
\begin{equation}\label{eq:OWP}
\cP = \{\iO(\PRP(k,\cdot)): \zo^n\rightarrow \zo^n\}, 
\end{equation}
where $\iO$ is a sub-exponentially secure iO. The trapdoor of the permutation $\iO(\PRP(k,\cdot))$ is the key $k$. Similar to \cref{thm:owf}, we set the security parameter $\secp = \poly(n)$ to be a sufficiently large polynomial. We will also pad the obfuscated circuit with sufficiently many dummy gates so that its size matches other obfuscated circuits later in our proof. 

Thanks to the similarity between puncturable PRF and OP-PRP, we can prove this theorem following a very similar template as the proof of \cref{thm:owf}: first, we will transform any inverter of $\cP$ to a pre-image sampler for $\cP$ itself. \footnote{This step is more compact than the previous proof that transforms an inverter to a pre-image sampler for a \textbf{different} function.} Then, with a pre-image sampler in hand we can carry out a similar argument as in \cref{sec:perfect_owf_sampler} to certify $\coNP$. 

\begin{proof}
    Fix sufficiently large exponential function $T$ and polynomial $p$. Let $(\PRP, \PRP^{-1}, \permute, $ $\Eval, \Eval^{-1})$ be an OP-PRP for the class of $(T,p)$-decomposable permutations, according to \cref{thm:OP-PRP}. Let's prove the theorem by contrapositive, and suppose $A^*$ is a PPT adversary for the OWP candidate $\cP = \{\iO(\PRP(k, \cdot))\}$, so that 
    \[
    \Pr_{P\gets\cP, y\gets\zo^n}\left[A^*(P, y) = P^{-1}(y) \right]\ge 2^{n^{3\delta} - n}. 
    \]
    We first transform $A^*$ to a pre-image sampler $A$. 
    \begin{center}
    \begin{minipage}{0.9\textwidth}
        \textbf{The pre-image sampler} $A(P,y)$: 
        
            Sample an OP-PRP key $k'$, run $A^*(\iO(P\circ \PRP(k',\cdot)), y)\rightarrow x$, compute $z=\PRP(k',x)$, and output $z$ if $P(z)=y$. Otherwise output $\bot$. 
    \end{minipage}
    \end{center}

We prove that $A$ is an approximate pre-image sampler for polynomial-size circuits mapping $\zo^n$ to $\zo^n$, satisfying the similar conditions as in the previous proof (Claim~\ref{clm:owf_intermediate_sampler}). 
\begin{claim}\label[claim]{clm:owp_intermediate_sampler}
Assume $A^*$ is a PPT algorithm breaking the $2^{n^{3\delta} - n}$-security of $\cP$. Then $A$ is a PPT algorithm satisfying the following conditions: 
    \begin{itemize}
    \item \emph{Success probability: }for randomly sampled $P\gets\cP$ and $y\in\zo^n$, $A(P,y)$ outputs $P^{-1}(y)$ with probability at least $2^{n^{2\delta}-n}$. 
    \item \emph{Functional equivalence: }if $g,g':\zo^n\rightarrow \zo^n$ are functionally equivalent polynomial-size circuits, then for any $y\in \zo^*$, $A(g,y)$ and $A(g',y)$ are at most $(2^n\cdot 2^{-\lambda^{\Omega(1)}})$-far. 
    \item \emph{Uniformity on pre-images: }for every polynomial-size circuit $g:\zo^n\rightarrow \zo^n$ and every $y\in\im(g)$, the distribution of $A(g,y)$ is at most $(2^{n}\cdot 2^{-\lambda^{\Omega(1)}})$-far from a distribution that outputs $\bot$ with the same probability as $A(g,y)$ and otherwise outputs a uniform pre-image in $g^{-1}(y)$. 
\end{itemize}
\end{claim}
Assuming this claim and given the pre-image sampler $A$, the rest of the proof for $\coNP\subseteq \AM$ infinitely often will be quite similar to the proof of $\cref{thm:owf}$, which we sketch: first plant $P$ in the manner
\[
P_{\varphi, y}(x) = \begin{cases}
    P(x) & \varphi(x) = 0,\\
    y & \varphi(x) = 1
\end{cases}
\]
where $\varphi$ is an arbitrary $\SAT$ instance, and then analyze the probability of the event $E$ where $A(P_{\varphi, y}, y) = x\in P_{\varphi, y}^{-1}(y)$ and $\varphi(x) = 0$. In the case where $\varphi$ is unsatisfiable, $P_{\varphi, y}$ is functionally equivalent to $P$, so $\Pr[E]$ is lower bounded by $$2^{n^{2\delta}-n} - 2^n\cdot \subexpnegl$$ by the first two conditions in the above claim, while in the case where $\varphi$ is satisfiable, $\Pr[E]$ is upper bounded by $$2^{n^{\delta}-n} + 2^n\cdot \subexpnegl$$ using the third condition in the above claim, and the fact that $\deg P y = 1$. These two bounds implies that the unsatisfiability of $\varphi$ can be certified using \cref{thm: improved GS}, and thus $\coNP\subseteq \AM$ infinitely often. 

It then suffices to prove Claim~\ref{clm:owp_intermediate_sampler}, that $A$ satisfies all three conditions. 
\begin{proof}[Proof of Claim~\ref{clm:owp_intermediate_sampler}]
    For the first condition, it suffices to prove that $P = \iO(\PRP(k,\cdot))$ and $\iO(P\circ \PRP(k',\cdot))$ are computationally indistinguishable. We establish a sequence of hybrids: 
    \begin{itemize}
        \item \Hyb{1}: $\hat{P} \gets \iO(\iO(\PRP(k', \cdot))\circ \PRP(k, \cdot))$, where $k,k'$ are independently sampled OP-PRP keys. $\hat P$ has the same distribution as $\iO(P\circ \PRP(k',\cdot))$. 
        \item \Hyb{2}: $\hat{P} \gets \iO(\PRP(k', \cdot)\circ \PRP(k, \cdot))$. 
        
        This is indistinguishable to \Hyb{1}, with distinguishing advantage at most $\subexpnegl$, due to $\iO$ security. 
        \item \Hyb{3}: $\hat P\gets\iO\left(\PRP(k', \cdot)\circ \Eval(k^{\PRP^{-1}(k', \cdot), 0}, \cdot)\right)$,\\
        where $k^{\PRP^{-1}(k', \cdot), 0} = \permute(k, \PRP^{-1}(k', \cdot), 0)$ (this is allowed since $\PRP^{-1}(k',\cdot)$ itself is $(T,p)$-decomposable).
        
        Note that $k^{\PRP^{-1}(k', \cdot), 0}$ and $k$ evaluates to the same permutation, so \Hyb{3} is indistinguishable to \Hyb{2}, due to the security of $\iO$.
        \item \Hyb{4}: $\hat P\gets\iO\left(\PRP(k', \cdot)\circ \Eval(k^{\PRP^{-1}(k', \cdot), 1}, \cdot)\right)$\\
        where $k^{\PRP^{-1}(k', \cdot), 1} = \permute(k, \PRP^{-1}(k', \cdot), 1)$.
        
        This is indistinguishable to \Hyb{3} due to the security of OP-PRP. 
        \item \Hyb{5}: $\hat P\gets\iO\left(\PRP(k, \cdot)\right)$. 
        
        Note that $\Eval(k^{\PRP^{-1}(k', \cdot), 1}, \cdot)$ is functionally equivalent to $\PRP^{-1}(k', \cdot)\circ \PRP(k, \cdot)$, so the obfuscated circuit in \Hyb{4} is functionally equivalent to $\PRP(k',\cdot)\circ \PRP^{-1}(k', \cdot)\circ\PRP(k, \cdot)\equiv \PRP(k,\cdot)$. Therefore \Hyb{4} is indistinguishable to \Hyb{5} due to the security of $\iO$. 
    \end{itemize}

    The second condition, `functional equivalence', follows from the security of $\iO$, as before. 

    For the third condition, it suffices to show that for any distinct $z_1, z_2\in g^{-1}(y)$, 
    \[
    \Pr[A(g, y) = z_1] - \Pr[A(g,y) = z_2]\le \subexpnegl. 
    \]
    We will again prove by constructing a sequence of hybrids. 
\begin{itemize}
    \item \Hyb{1}: sample OP-PRP key $k$, run $x\gets A^*(\iO(g\circ \PRP(k,\cdot)),y)$, and win if $\PRP(k, x) = z_1$. The winning probability equals $\Pr[A(g, y) = z_1]$. 
    \item \Hyb{2}: replace $\PRP(k, \cdot)$ with $\Eval(k^{\tau, 0},\cdot)$, where $\tau = (z_1\, z_2)$ is the permutation over $\zo^n$ that only swaps $z_1$ and $z_2$, and $k^{\tau, 0} = \permute(k, \tau, 0)$.

    Note that $\Eval(k^{\tau, 0},\cdot)$ is functionally equivalent to $\PRP(k, \cdot)$, so the winning probability between \Hyb{2} and \Hyb{1} differ by at most $2^{-\lambda^{\Omega(1)}}$. 
    
    \item \Hyb{3}: replace $k^{\tau, 0}$ by $k^{\tau, 1} = \permute(k, \tau, 1)$. 
    
    The indistinguishability between \Hyb{3} and \Hyb{2} is due to the security of the OP-PRP. 

    \item \Hyb{4}: replace $\Eval(k^{\tau, 1}, \cdot )$ by $\tau\circ\PRP(k, \cdot)$, which are functionally equivalent. 
    
    The indistinguishability follows from the security of $\iO$. 

    \item \Hyb{5}: change the winning condition from $\tau\circ\PRP(k, x) = z_1$ to $\PRP(k, x) = z_2$, which are equivalent since $\tau$ swaps $z_1$ and $z_2$. 

    \item\Hyb{6}: instead of running $x\gets A^*(\iO(g\circ \tau\circ \PRP(k,\cdot)),y)$, run $x\gets A^*(\iO(g\circ \PRP(k,\cdot)),y)$ with the winning condition $\PRP(k, x) = z_2$. The winning probability now equals $ \Pr[A(g,y) = z_2]$. 
    
    Note that because $z_1,z_2\in g^{-1}(y)$, $g$ and $g\circ \tau $ are functionally equivalent, and the indistinguishability of \Hyb5 and \Hyb6 follows from the security of $\iO$. 
\end{itemize}
Let $D=|g^{-1}(y)|$ and $q=\Pr[A(g,y)\neq\bot]$. Averaging over $z_2$ gives $|\Pr[A(g,y)=z]-q/D|\le\subexpnegl$ for every $z\in g^{-1}(y)$. Hence, the statistical distance from the distribution that outputs $\bot$ with probability $1-q$ and otherwise a uniform pre-image is at most $D\cdot\subexpnegl\le 2^n\cdot\subexpnegl$. 
\end{proof}
    
\end{proof}

%% file: 5-OIHF.tex
\section{Output Intractable Hash Functions from $\iO$ and  $\NP\not\subseteq_\inof \coAM$}\label{sec:output-intractability}
In this section, we show that assuming $\NP\not\subseteq_\inof \coAM$, the family of obfuscated puncturable PRFs (\cref{eq:owf_candidate}) 
\[
\cH = \{\iO(F):\zo^n\rightarrow \zo^m\}
\]
is not only a family of OWFs (as shown in \cref{sec:owf}), but more generally a family of output intractable functions for any $t$-ary relations, where $t$ is an arbitrary polynomial. 

We begin with defining output intractability. 
\begin{definition}[Output Intractability]\label[definition]{def:output-intratability}
    Let $t$ be a function representing arity. Let $\cR = \{R_m\subseteq \left(\{0,1\}^{m}\right)^{t}\}$ be a $t$-ary relation ensemble. 
    A family of functions $\cH = \{H_{k}:\{0,1\}^{n}\rightarrow \{0,1\}^{m}\}$ is $\epsilon$-secure $\cR$-output intractable if for every PPT (resp. polynomial-size) adversary $\cA$ and sufficiently large $n$ and $m$, 
    \[
    \probcond{x_i\neq x_j{\rm ~for~all~}i\neq j{\rm~and}\\\left(H_k(x_1), H_k(x_2),\dots,H_k(x_t)\right)\in R_m}{\cA(1^\secp, H_k)\rightarrow (x_1, x_2,\dots, x_t)}\le\epsilon. 
    \]
\end{definition}

A 1-ary output-intractable hash function avoids outputting elements belonging to a set $R\subset\zo^m$. Loosely speaking, a one-way function is similar to 1-ary output intractable with regard to a random singleton $R = \{y\}$, according to Lemma~\ref{lem:invert_random_y}. We will make this connection formal in the end of this section. Another special case of output-intractability is \emph{collision resistance}: collision resistance is equivalent to ${\sf Id}$-output intractability where ${\sf Id} = \{(y, y): y\in\zo^m\}$ is the (2-ary) equality relation. 

\begin{theorem}\label{thm:OIHF}
    For any functions $\omega(\log n)\le r\le o(n)$ and $t= \poly(n)$, there exists an output-intractable hash function family $\cH$ such that for any $t$-ary relation ensemble $\cR$, $\cH$ is $(\mu\cdot 4^{tr})$-secure $\cR$-output intractable against PPT adversaries, where $\mu$ is the density of $\cR$ defined as 
    \[
    \mu = \Pr_{y_1,\dots,y_t\gets\{0,1\}^m}\left[(y_1,\dots, y_t)\in \cR\right], 
    \]
    assuming all of the following hold: 
    \begin{itemize}
        \item $\NP[r]\not\subseteq_\inof \coAM$, where $\NP[r]$ denote the set of $\NP$ languages with certificate length at most $r$, and 
        \item there exists a sub-exponentially secure iO. 
    \end{itemize}
\end{theorem}
Note that our hash function family $\cH$ is $\cR$-output-intractable for \textbf{any} sparse relation $\cR$, including those are inefficient to construct. Any truly random function is $(\mu\cdot \poly(n))$-secure $\cR$-output intractable, so for $t=O(1)$ or for relations whose sparsity is exponentially small in its arity $t$, we get a near-optimal output-intractable hash function family. 

As mentioned, we will show that the candidate hash function family $\cH$ is a family of obfuscated puncturable PRFs, a similar construction as the one-way function family (\cref{eq:owf_candidate}) in \cref{sec:owf}: 
\begin{equation}\label{eq:oihf_candidate}
    \cH = \{\iO(F):\zo^n\rightarrow \zo^m\}, 
\end{equation}
using sub-exponentially secure indistinguishability obfuscator $\iO$ and puncturable PRF $F$ (sub-exponentially secure puncturable PRF exists from the assumptions we made, using \cref{lem:pprf_from_NPvscoNP}). Throughout the proof, the security parameter we use whenever running $\iO$ or building a PRF is $\lambda$, which we will eventually set to be a sufficiently large polynomial $\lambda = \poly(n,m,t)$. We will also pad the obfuscated circuit with sufficiently many dummy gates so that its size matches other obfuscated circuits later in our proof. 

Our proof will follow a similar strategy as in \cref{sec:owf}: first we will transform any adversary for the output-intractability of $\cH$ to a `nice sampler', and then we will use a `nice sampler' to construct an $\AM$ algorithm for $\UNSAT$. To get a sense of what should a `nice sampler' be like, we start with analyzing the special case of output-intractability, collision resistance. 

\subsection{Warm-up: the special case, collision resistance}\label{sec:crhf_perfect_sampler}
We say that a PPT algorithm $A$ is a \emph{collision finder} if given a polynomial-size circuit $f:\zo^n\rightarrow\zo^{n-1}$, it either outputs a pair of collisions $x\neq x'$ that $f(x) = f(x')$, or outputs $\bot$. In the case where $A(f)$ outputs a valid pair of collisions $\{x,x'\}$ and $f(x) = f(x')=y$, we also say that $A(f)$ outputs a collision on $y$. 
Similar to the previous section, we define a \emph{perfect collision sampler} to satisfy the following conditions analogous to the perfect pre-image sampler (\cref{def:perfect_owf_sampler}): 
\begin{itemize}
    \item \emph{Functional equivalence: }if $f,f':\zo^n\rightarrow \zo^{n-1}$ are functionally equivalent polynomial-size circuits, then $A(f)$ and $A(f')$ are identically distributed. 
    \item \emph{Uniformity on pre-images: }for every polynomial-size circuit $f:\zo^n\rightarrow \zo^{n-1}$ and every $y\in\im(f)$, the distribution of $A(f)$ conditioning on outputting a collision on $y$, is uniform over all pairs $\{\{x,x'\}:x\neq x', f(x) = f(x') = y\}$. 
\end{itemize}
A perfect collision sampler is an ideal collision finder that behaves as if it looks at the truth table of $f$, and outputs a random pair of collisions on $y$. 
We can use a perfect collision sampler to construct an $\AM$ algorithm for $\UNSAT$. 
\begin{theorem}\label{thm:crhf_perfect_sampler}
    Suppose a PPT algorithm $\algo$ is a perfect collision sampler for polynomial-size circuits mapping $\zo^n$ to $\zo^{n-1}$. Suppose for infinitely many $n$, there is a polynomial-size $f: \zo^n \to \zo^{n-1}$ and a string $y^\star \in \zo^{n-1}$ such that 
    \begin{itemize}
        \item $f$ and $y^*$ can be constructed by uniform Turing machines, 
        \item $\Pr[\algo(f)$ outputs a collision on $y^*]\ge 2^{-n}$, and
        \item $\deg{f}{y^\star} \leq 2^{n/3}$.
    \end{itemize}
    Then $\NP \subseteq \coAM$ infinitely often.
\end{theorem}
\begin{proof}
    Let $0<\delta <1$ be a sufficiently small constant we choose later. Fix an arbitrary $\SAT$ instance $\varphi:\zo^{n^{\delta}}\rightarrow \zo$. We will abuse the notation and denote $\varphi(x) = \varphi(x_{1\dots n^\delta})$ for every $x\in\zo^n$. 
    Define 
    \[f_\varphi(x) = \begin{cases}
        f(x), & \varphi(x) = 0 \\
        y^*, & \varphi(x) = 1
    \end{cases}, \]
    planting $y^*$ to the coordinates of $f$ that contains a satisfying assignment of $\varphi$ in its prefix. This planted function is the same as those in \cref{sec:owf}. 
    We will look at the probability of the event $E = E_1\land E_2$ that $A(f_\varphi)$ outputs an $\{x,x'\}$ such that both $E_1$ and $E_2$ hold:
        \begin{itemize}
            \item[$E_1$:] $f_\varphi(x) = f_\varphi(x') = y^*$, and 
            \item[$E_2$:] $\varphi(x) = \varphi(x') = 0$. 
        \end{itemize}
    
    \begin{claim}
        If $\varphi$ is unsatisfiable, then 
        \[\Pr[E]\ge 2^{-n}. \]
    \end{claim}
    \begin{proof}
        If $\varphi$ is unsatisfiable, then $f_\varphi$ is functionally equivalent to $f$, and $E$ is just $E_1$. So $\Pr[E] = \Pr[A(f)$ outputs a collision on $y^*]\ge 2^{-n}$.
    \end{proof}
    
    \begin{claim}
        If $\varphi$ is satisfiable, then 
        \[\Pr[E] \leq 2^{-n}/2. \]
    \end{claim}
    \begin{proof}
        Note that $\Pr[E] \leq \Pr[E_2 | E_1]$. We upper bound the latter probability. $E_1$ holds whenever $\{x,x'\}\gets A(f)$ are distinct elements in $f_\varphi^{-1}(y^*)$. $E$ holds if in addition $\varphi(x) = \varphi(x')=0$, and in particular $x,x'\in f^{-1}(y^*)$.  Because $\algo$ is uniform on pre-images,
        \[
        \begin{split}
         \Pr[E_2 | E_1] \le \frac{\binom{\deg{f}{y^\star}}{2}}{\binom{2^{n-n^\delta}}{2}} \leq \frac{(2^{n/3})^2}{\binom{2^{n-n^{\delta}}}{2}} \leq 2^{-n}/2
        \end{split}\]
        for a sufficiently large $n$.
    \end{proof}
    Note that given $\varphi$ and the random tape of $A$, $E$ can be computed by a uniform Turing machine in polynomial time. By the two claims above, we can use \cref{thm: improved GS} to get an $\AM$ algorithm for $\UNSAT$. 
\end{proof}

\subsection{Full proof of \cref{thm:OIHF}}
Our full proof generalizes the above idea for collision resistance to any $t$-ary sparse relation $\cR$. 
\begin{proof}
Recall that our candidate $t$-ary output-intractable hash function family is 
\[
\cH = \{\iO(F): \zo^n\rightarrow \zo^m\}, 
\]
where $\iO$ is a sub-exponentially secure iO, and $F$ is a sub-exponentially secure puncturable PRF (using \cref{lem:pprf_from_NPvscoNP}, our assumptions of the sub-exponentially secure iO, and $\NP\not\subseteq_{\inof}\coAM$), whose security parameter $\lambda$ will be set to a sufficiently large polynomial $\poly(n,m,t)$.
We prove the contrapositive, using an adversary for the $\cR$-output-intractability of $\cH$ to construct an $\AM$ algorithm for $\UNSAT$. Similar to \cref{sec:owf_full_analysis}, our proof will split into two step: in the first step we show how to transform any adversary for the $\cR$-output-intractability of $\cH$ to a `$t$-ary pre-image sampler' satisfying certain desirable conditions that generalizes those of a perfect collision sampler. Then in the second step we show how to use a $t$-ary pre-image sampler to construct an $\AM$ algorithm for $\UNSAT$.

Let $\cR$ be any $t$-ary relation ensemble whose density is $\mu$, and suppose $A^*$ is a PPT adversary that breaks the $\cR$-output intractability of $\cH$ with probability at least $\mu\cdot 4^{tr}$, i.e., for infinitely many $m\in \N$, 
    \begin{equation*}
    \Pr_{f\gets\cH, \ary{x}\gets A^*(f)}\left[\begin{array}{c}
         x_i\neq x_j{\rm ~for~all~}i\neq j{\rm~and~}f(\ary{x})\in \cR
    \end{array}\right]\ge\mu\cdot 4^{tr},  
    \end{equation*}
where $\ary{x} = (x_1,\dots, x_t)$ denotes a $t$-ary tuple in $(\zo^n)^t$, and $f(\ary{x}) = (f(x_1),\dots, f(x_t))$. Note that the density of $\cR$ is $\mu$, so there exists a tuple $\ary{y}^*\in(\zo^m)^t$ such that 
\begin{equation}\label{eq:y^*}
   \Pr_{f\gets\cH, \ary{x}\gets A^*(f)}\left[\begin{array}{c}
         x_i\neq x_j{\rm ~for~all~}i\neq j{\rm~and~}f(\ary{x})=\ary{y}^*
    \end{array}\right]\ge 4^{tr}/(2^m)^t = 2^{(2r-m)t}.  
\end{equation}
One can interpret $A^*$ as breaking the $\cR_*$-output-intractability of $\cH$, where $\cR_* = \{\ary y^*\}$ is a $t$-ary single relation. 

We will construct an intermediate algorithm $A$ that samples a tuple whose entries are all distinct, uniformly from $f^{-1}(\ary{y}^*)$ up to a negligible statistical error, in the same sense as a collision sampler in \cref{sec:crhf_perfect_sampler} or a pre-image sampler in \cref{sec:owf}. Let $(\PRP, \PRP^{-1}, \permute, \Eval, \Eval^{-1})$ be an OP-PRP over domain $\zo^n$ (the existence follow from the existence of sub-exponentially secure iO and puncturable PRF, according to \cref{thm:OP-PRP}). 
    \begin{center}
        \begin{minipage}{0.9\textwidth}
        \textbf{The $t$-ary pre-image sampler $A(f, \ary{y})$: }
        
        \hspace{2em}Sample an OP-PRP key $k$, run $\ary{x}\gets A^*\left( \iO(f\circ\PRP(k,\cdot))\right)$. If the entries of $\ary x$ are all distinct and $f(\PRP(k,\ary{x})) = \ary{y}$ then output the tuple $\PRP(k,\ary{x})$. Otherwise output $\bot$. 
        \end{minipage}
    \end{center}

\begin{claim}\label[claim]{clm:oihf_intermediate_sampler}
Assume $A^*$ and $\ary{y}^*$ are described as above. Then $A$ is a PPT algorithm satisfying the following conditions: 
    \begin{itemize}
    \item \emph{Success probability: }for $f\gets\cH$, $A(f, \ary{y}^*)$ outputs a tuple in $f^{-1}(\ary{y}^*)$ with probability at least $2^{(2r-m)t}- 2^{2n}\cdot \subexpnegl$. 
    \item \emph{Functional equivalence: }if $f,f':\zo^n\rightarrow \zo^m$ are functionally equivalent polynomial-size circuits, then for any $\ary y$, $A(f, \ary y)$ and $A(f', \ary y)$ are at most $(2^{nt}\cdot 2^{-\lambda^{\Omega(1)}})$-far. 
    \item \emph{Uniformity on pre-images: }for every polynomial-size circuit $f:\zo^n\rightarrow \zo^m$ and any $\ary{y}\in(\im(f))^t$, the distribution of $A(f, \ary y)$ is at most $(2^{nt}\cdot 2^{-\lambda^{\Omega(1)}})$-far from the distribution that outputs $\bot$ with probability $\Pr[A(f,\ary y)=\bot]$ and otherwise outputs a uniform tuple of distinct entries from $f^{-1}(\ary y)$. If no such tuple exists, both distributions always output $\bot$.
\end{itemize}
\end{claim}
Let's first finish the proof assuming the above claim holds.     
Let $\varphi:\zo^r\rightarrow \zo$ be any $\coNP[r]$ instance. We will abuse the notation and write $\varphi(x) = 1$ if and only if $\varphi(x_{1\dots r}) = 1$, for every binary string $x$ of length at least $r$, where $x_{1\dots, r}$ is the first $r$ bits of $x$. For every tuple $\ary{y} = (y_1,\dots, y_t)\in \{0,1\}^m$, define  
    \begin{equation*}
        G_{\varphi,{\bf y}}(x) = \begin{cases}
            y_i & {\rm if~}\varphi(x) = 1{\rm~and~the~last~}\lceil \log t\rceil{\rm~bits~of~}x{\rm~encodes~}i,\\
            G(x) & {\rm otherwise}
        \end{cases}. 
    \end{equation*}
    For sufficiently large $n$, $r+\lceil\log t\rceil<n$, so the $\varphi$-witness (if any) in the prefix of $x$ and the encoding of $i$ are separated. Note that when $\varphi$ is not satisfiable, $G_{\varphi, {\bf y}}$ and $G$ are functionally equivalent. When $\varphi\in \SAT$, for each $i\in[t]$, at least $2^{n-r-\lceil \log t\rceil}$ coordinates, each containing a satisfying assignment for $\varphi$, are planted to $y_i$. For any $\ary y\in(\zo^m)^t$, let's run $\ary{x}\gets A(f_{\varphi, \ary{y}},\ary y)$ on $f\gets\cH$, and consider the event $E^{\ary y} = E_1^{\ary y}\land E_2^{\ary y}$ where:
    \begin{itemize}
        \item[$E_1^{\ary y}$:]$f_{\varphi, \ary{y}}(\ary x) = \ary y$, i.e., $A$ successfully finds a sequence of pre-images for $y_1,\dots, y_t$, and 
        \item[$E_2^{\ary y}$:]$\varphi(x_i)=0$ for all $i\in[t]$, or shorthandedly $\varphi(\ary x) =\ary 0$. 
    \end{itemize}
    \begin{claim}\label[claim]{clm:oi-unsat}
    If $\varphi$ is unsatisfiable, then for $\ary y^*$ defined in \cref{eq:y^*}, 
        \[
        \Pr_{f\gets\cH}\left[E^{\ary y^*}\right]\ge 2^{(2r-m)t} -2^{nt}\cdot \subexpnegl.  
        \]
    \end{claim}
    \begin{proof}
        When $\varphi$ is unsatisfiable, $f$ and $f_{\varphi, \ary{y}^*}$ are functionally equivalent, and $E^{\ary y^*}$ is just $E_1^{\ary y^*}$. By the success probability and functional equivalence of $A(f, \ary y^*)$, 
        \[
        \Pr[E^{\ary y^*}] = \Pr_{f\gets\cH,\ary x\gets A(f, \ary y^*)}[f(\ary x) = \ary y^*] - 2^{nt}\cdot\subexpnegl\ge 2^{(2r-m)t}-2^{nt}\cdot\subexpnegl. 
        \]
    \end{proof}

    \begin{claim}\label[claim]{clm:oi-sat}
        If $\varphi$ is satisfiable, then for any $\ary y\in(\zo^m)^t$, 
        \[
        \Pr_{f\gets\cH}[E^{\ary y}]\le 2^{(2r-m)t}/3. 
        \]
    \end{claim}
    \begin{proof}
       Fix any $\ary y$, and first fix $f\in\cH$. Apply the third property in Claim~\ref{clm:oihf_intermediate_sampler} to $A(f_{\varphi,\ary y},\ary y)$. Replacing its output by the comparison distribution changes the probability of $E^{\ary y}$ by at most $2^{nt}\cdot\subexpnegl$. This distribution outputs $\bot$ or a uniformly random tuple of distinct pre-images of $\ary y$ under $f_{\varphi,\ary y}$. Its total success probability is at most one, and every nonwitness tuple in $f_{\varphi,\ary y}^{-1}(\ary y)$ also belongs to $f^{-1}(\ary y)$. Hence,
       \[
       \Pr_A[E^{\ary y}\mid f]\le \frac{|\{\ary x\in f^{-1}(\ary y):\ary x{\rm~are~all~distinct}\}|}{2^{(n-r-\lceil \log t\rceil )t}} + 2^{nt}\cdot\subexpnegl,
       \]
       where the denominator lower bounds the number of tuples with distinct entries in $f_{\varphi, \ary y}^{-1}(\ary y)$. Indeed, for each $i\in[t]$, at least $2^{n-r-\lceil\log t\rceil}$ coordinates are planted to $y_i$ in the block whose suffix encodes $i$. These blocks are disjoint even when some $y_i$ coincide, so choosing one coordinate from each block always gives a tuple with distinct entries.
       
       Averaging over $f\gets\cH$, we now only need to upper bound the expected number of $\ary x\in f^{-1}(\ary y)$ that are all distinct. Denote this set of pre-images to be $S_{f}$. We will use the fact that $f\gets\cH$ is a sub-exponentially secure PRF. If $f$ were truly random, then
       \[
       \E_f[|S_f|] = \sum_{\ary x{\rm~are~all~distinct}}\Pr_f[f(\ary x) = \ary y]\le 2^{t(n-m)}. 
       \]
       Adding back the loss incurred by $f$ being a PRF, we have 
        \[
        \E_f[|S_f|]\le 2^{(n-m)t} + 2^{nt}\cdot \subexpnegl. 
        \]
        Then adding back the statistical error, we have 
        \[
        \begin{split}
        \Pr[E^{\ary y}]\le & 2^{-(n-r-\lceil \log t\rceil)t}\cdot \E_f[|S_f|] +2^{nt}\cdot \subexpnegl \\
        \le &  2^{-(n-r-\lceil \log t\rceil)t}\cdot 2^{(n-m)t } +2^{nt}\cdot \subexpnegl \\
         = & 2^{(r+\lceil \log t\rceil-m)t} +2^{nt}\cdot \subexpnegl. 
        \end{split}
        \]
    For $r = \omega(\log n)$, $t = \poly(n)$ and a sufficiently large $\lambda = \poly(n,m,t)$, the above implies that 
    \[
    \Pr[E^{\ary y}]\le 2^{(2r-m)t}/3. 
    \]
    \end{proof}
    Let's use these two claims to construct an $\AM$ algorithm for refuting $\varphi$. 
    There exists a PPT algorithm given $\varphi$, constructs a polynomial-size circuit $C(R,\ary y)$ that computes $E^{\ary y}$, where $R$ represents the randomness for sampling $f\gets\cH$ and the random tape of $A$. Claim~\ref{clm:oi-unsat} and Claim~\ref{clm:oi-sat} imply that for $q:=2\cdot 2^{(2r-m)t}/3$, 
    \begin{itemize}
        \item if $\varphi\not\in \SAT$ then $\exists \ary y$, $\Pr_R[C(R,\ary y)=1]\ge q$, and 
        \item  if $\varphi\in \SAT$ then $\forall \ary y$, $\Pr_R[C(R,\ary y)=1]\le q/2$. 
    \end{itemize}
    By taking $s=mt+1$ independent runs of $C(\cdot, \ary y)$ and taking a union bound, we have 
    \begin{itemize}
        \item if $\varphi\not\in \SAT$ then  $\Pr_{R^1,\dots, R^{s}}[\exists \ary y,\,\bigwedge_{i=1}^sC(R^i,\ary y)=1]\ge q^s$, and 
        \item  if $\varphi\in \SAT$ then  $\Pr_{R^1,\dots, R^s}[\exists \ary y,\,\bigwedge_{i=1}^sC(R^i,\ary y)=1]\le 2^{mt}\cdot (q/2)^s = q^s\cdot 2^{mt-s} = q^s/2$.
    \end{itemize}
    Applying \cref{thm: improved GS} for non-deterministic circuit gives an $\AM$ algorithm that certifies $\varphi\not\in \SAT$, and therefore solving $\coNP[r]$ infinitely often. 

It remains to prove that the $t$-ary pre-image sampler $A$ satisfies the desired conditions in Claim~\ref{clm:oihf_intermediate_sampler}. 
\begin{proof}[Proof of Claim~\ref{clm:oihf_intermediate_sampler}]
\emergencystretch=3em
For the first condition, let's first argue that $\cH=\{\iO(F)\}$ and $\cH'=\{\iO(\iO(F)\circ \PRP(k, \cdot))\}$ are indistinguishable. To see this, note that $\iO(F)\circ \PRP(k, \cdot)$ is a puncturable PRF, since one can puncture at $x^*$ by puncturing $F$ at $\PRP(k, x^*)$. By \cref{lemma: PRF family doesn't matter after iO}, the two families are $\poly(n)\cdot 2^{n}\cdot \subexpnegl$ computationally indistinguishable. Therefore, 
\[
\begin{split}
    \Pr_{\ary x\gets A(f, \ary y^*)}[ f(\ary x) = \ary y^*]=&\Pr_{g\gets \cH',\ary x\gets A^*(g)}[\,\ary x{\rm~are~all~distinct~and~}g(\ary x) = \ary y^*]\\
    \ge & \Pr_{f\gets \cH,\ary x\gets A^*(f)}[\,\ary x{\rm~are~all~distinct~and~}f(\ary x) = \ary y^*] - 2^{2n}\cdot \subexpnegl. 
\end{split}
\]
By \cref{eq:y^*}, the above is at least $2^{(2r-m)t}- 2^{2n}\cdot \subexpnegl$. 

The second condition, functional equivalence, follows simply from the sub-exponential security of $\iO$, and that the support of $A(f,\ary y)$ is at most $2^{nt}$. 
        
To show the third condition, uniformity on pre-images, we will prove the following inequality: for any $f$, any $\ary u, \ary v\in f^{-1}(\ary y)$, where $u_1,\dots, u_t$ are all distinct, and $v_1,\dots, v_t$ are all distinct, 
\[
\Pr[A(f,\ary y) = \ary u]-\Pr[A(f,\ary y) = \ary v]\le \subexpnegl. 
\]
To see why this suffices, let $D$ be the number of tuples with distinct entries in $f^{-1}(\ary y)$ and let $q=\Pr[A(f,\ary y)\ne\bot]$. If $D=0$, the sampler always outputs $\bot$. Otherwise, averaging the point-probability bounds over $\ary v$ gives
\[
\left|\Pr[A(f,\ary y)=\ary u]-q/D\right|\le\subexpnegl
\]
for each valid tuple $\ary u$. Thus the statistical distance from the distribution that outputs $\bot$ with probability $1-q$ and otherwise a uniform valid tuple is at most $D\cdot\subexpnegl\le 2^{nt}\cdot\subexpnegl$.

We will prove by constructing a sequence of hybrids, similar to the proof of \cref{thm:owp} which also uses OP-PRP. Before describing the hybrids, we first claim that there exists a permutation $\tau$ over $\zo^n$ that $\tau$ is identity for any $x\not\in\{u_1,\dots, u_t\}\cup\{v_1,\dots, v_t\}$, and maps $\ary u$ to $\ary v$, i.e., 
\[
\begin{split}
    \tau(u_1) = v_1, \; \tau(u_2) = v_2,\;\dots,\;\tau(u_t) = v_t, 
\end{split}
\]
and moreover $\tau$ is $(2t, \poly)$-decomposable. One can construct such a permutation by induction: set $\tau = \tau'\circ\tau_0$, where $\tau_0=(u_1\, v_1)$ swaps $u_1$ and $v_1$, and $\tau'$ is the permutation mapping $(\tau_0(u_2),\dots, \tau_0(u_t))$ to $(v_2, \dots , v_t)$, by induction hypothesis. It's obvious to see that $\tau$ is $(2t, \poly)$-decomposable. Now we describe the sequence of hybrids. 
\begin{itemize}
    \item \Hyb{1}: sample OP-PRP key $k$, run $x\gets A^*(\iO(f\circ \PRP(k,\cdot)))$, and win if $\PRP(k, x) = \ary v$. The winning probability equals $\Pr[A(f,\ary y) = \ary v]$. 
    \item \Hyb{2}: replace $\PRP(k, \cdot)$ with $\Eval(k^{\tau, 0},\cdot)$,\\
    where $\tau$ is defined as above, and $k^{\tau, 0} = \permute(k, \tau, 0)$.

    Note that $\Eval(k^{\tau, 0},\cdot)$ is functionally equivalent to $\PRP(k, \cdot)$, so the winning probability between \Hyb{2} and \Hyb{1} differ by at most $2^{-\lambda^{\Omega(1)}}$. 
    
    \item \Hyb{3}: replace $k^{\tau, 0}$ by $k^{\tau, 1} = \permute(k, \tau, 1)$. 
    
    The indistinguishability between \Hyb{3} and \Hyb{2} is due to the security of the OP-PRP. 

    \item \Hyb{4}: replace $\Eval(k^{\tau, 1}, \cdot )$ by $\tau\circ\PRP(k, \cdot)$, which are functionally equivalent. 
    
    The indistinguishability follows from the security of $\iO$. 

    \item \Hyb{5}: change the winning condition from $\tau\circ\PRP(k, x) = \ary v$ to $\PRP(k, x) = \ary u$, which are equivalent since $\tau(\ary u) = \ary v$. 

    \item\Hyb{6}: instead of running $x\gets A^*(\iO(f\circ \tau\circ \PRP(k,\cdot)))$, run $x\gets A^*(\iO(f\circ \PRP(k,\cdot)))$, with the winning condition $\PRP(k, x) = \ary u$. The winning probability now equals $ \Pr[A(g,y) = \ary u]$. 
    
    Note that because $\ary u, \ary v\in f^{-1}(\ary y)$, and $\tau$ is identity for any $x\not\in\{u_1,\dots, u_t\}\cup\{v_1,\dots,v_t\}$, $f$ and $f\circ \tau $ are functionally equivalent. Therefore the indistinguishability of \Hyb5 and \Hyb6 follows from the security of $\iO$. 
\end{itemize}
\end{proof}
\end{proof}

\subsection{Extensions of \cref{thm:OIHF}}\label{sec:oihf-extensions}
\paragraph{Public-key instantiation of our hash function.}Our construction of output-intractable hash functions is the family $\cH = \{\iO(F)\}$ (\cref{eq:oihf_candidate}), where each function is an obfuscation of a puncturable PRF. %
\cite{cryptoeprint:2026/741} shows that assuming sub-exponentially decomposed $\LWE$ assumption (a variant of $\LWE$ assumption introduced in \cite{C:AbrMalRoy25}) holds, then one can compile any iO scheme to a `pseudorandom obfuscation' such that for any puncturable PRF, its pseudorandom obfuscation is computationally indistinguishable to a uniform random string. 

\begin{theorem}[{\cite[Theorem 8]{cryptoeprint:2026/741}}]
    If the sub-exponential decomposed $\LWE$ assumption holds and $\iO$ is a sub-exponentially secure iO, then there is an iO scheme $\sf PRO$ that is sub-exponentially secure, and the distribution of ${\sf PRO}(F)$ is computationally indistinguishable to a uniform random string for any puncturable PRF $F$. 
\end{theorem}

Using this obfuscator $\sf PRO$ to replace $\iO$ in our construction, we get a construction of a family of output-intractable hash functions where a key can simply be a uniform random string, of the appropriate length. 

\paragraph{Regular output-intractable hash functions.}For $m\le n$, we can replace the puncturable PRF $F$ in our construction by an OP-PRP and get the following candidate of output-intractable hash functions: 
\[
\cH_{\sf reg}:=\{{\sf Trunc}_m(\iO(\PRP(k,\cdot)))\}, 
\]
where $\PRP$ is the permutation evaluation from the OP-PRP over domain $\zo^n$, and ${\sf Trunc}_m$ is the function that truncates an $n$-bit string to its $m$-bit prefix. When $n=m$ this is a family of permutations, which is the same construction as the one-way permutation family in \cref{sec:owp}. When $m<n$, the is a family of regular functions, offering a special structure compared to our original construction. 

We argue that $\cH_{\sf reg}$ is an output-intractable hash function family for any $t$-ary $\mu$-sparse relation $\cR$, in the same context of \cref{thm:OIHF}, as long as the security parameter is set to a sufficiently large polynomial $\poly(n,m,t)$. The proof of \cref{thm:OIHF} almost directly applies, with the same construction of the $t$-ary pre-image sampler $A$ and almost the same parameters, up to a few changes. Recall that in the proof of \cref{thm:OIHF}, there are two steps where we used the fact that $F$ is a puncturable PRF in our original construction: 
\begin{enumerate}
    \item In the proof of the first condition in Claim~\ref{clm:oihf_intermediate_sampler}, we used the fact that $F$ is a puncturable PRF to show 
\[
\cH = \{\iO(F)\},\;\cH' = \{\iO(\iO(F)\circ\PRP(k,\cdot))
\]
are computationally indistinguishable. We will have a similar indistinguishability switching $F$ to $\PRP(k',\cdot)$, between the two families 
\[
\cH_{\sf reg} = \{\iO({\sf Trunc}_m\circ\PRP(k,\cdot))\}, \; \cH_{\sf reg}'=\{\iO({\sf Trunc}_m\circ \iO(\PRP(k',\cdot))\circ \PRP(k,\cdot))\}, 
\]
since $\PRP(k',\cdot)$ itself is a decomposable permutation by which permuting an OP-PRP key is allowed. The formal argument for this is similar to the proof of the first condition in Claim~\ref{clm:owp_intermediate_sampler}. 
\item In Claim~\ref{clm:oi-sat}, upper bounding the probability in the satisfiable case, we used the pseudorandomness of $F$ to show that $\E_f[\deg{f}{y}^t]$ concentrates, for $f\gets\cH$. Now switching $F$ to an OP-PRP actually a simplification of this step: $\deg{f}{y} = 2^{n-m}$ for any $f\gets\cH_{\sf reg}$ and $y\in\zo^m$, so no concentration bound is needed.
\end{enumerate}
Up to these adaptations, the proof of \cref{thm:OIHF} shows that $\cH_{\sf reg}$ is output-intractable for the same parameters. 

\paragraph{$k$-fold one-way product functions.}\phantomsection\label{par:oihf-owpf}
For any polynomial $k = \poly(n)$, we argue that \cref{thm:OIHF} implies that $\cH$ is a family of near-optimal $k$-fold one-way product functions with uniform security $2^{(O(r)-\min\{n,m\})k}$, in the sense that
\[
\Pr_{f\gets\cH, \ary x\gets(\zo^n)^k}\left[A(f, f(\ary x))\rightarrow \ary x', f(\ary x') = f(\ary x) \right]\le 2^{(O(r)-\min\{n,m\})k}
\]
for any PPT algorithm $A$, assuming $\NP[r]\not\subseteq_{\inof}\coAM$. Specifically, taking $r = \Theta(n^\delta)$ for any sufficiently small constant $\delta>0$ and $m=n$, we get a near-optimal $2^{(n^\delta-n)k}$-secure $k$-fold one-way product function family, from $\NP\not\subseteq_\inof \coAM$. When $k=1$, this recovers \cref{thm:owf}. When replacing the puncturable PRF $F$ with an OP-PRP as described above, this gives a $k$-fold \emph{regular} one-way product function with the same security, and when $k=1$ we recover \cref{thm:owp}. Note that applying the result of \cite{FOCS:HolLom18}, which says near-optimal $k$-fold one-way product functions implies $k$-ary output-intractable hash functions, we get another construction (even though circular) of output-intractable hash functions. 

This implication comes from the fact that $\cH$ is $\cR$-output-intractable for any $\cR$, and in particular, $\cR$ can depend arbitrarily on the adversary. If an adversary $A$ breaks the $k$-fold security of $\cH$, then there exists a tuple $\ary y^*$ such that $A$ inverts with a sufficiently high probability (we will prove via the lemma below), and hence $A$ output breaks the $\cR$-output-intractability for the singleton relation $\cR = \{\ary y^*\}$\footnote{We count the arity of this relation as the number $l$ of distinct entries in $\ary y^*$, so that when $A$ inverts $\ary y^*$, it outputs at least $l$ distinct pre-images, matching the definition of an output-intractability adversary. }. The following lemma lower bounds the probability of $A$ inverting a random $k$-tuple $\ary y$, generalizes Lemma~\ref{lem:invert_random_y} to the $k$-fold setting. 
\begin{lemma}\label[lemma]{lem:invert_k_random_y}
    Suppose $A$ is any efficient algorithm and $\cH=\{f:\zo^n\rightarrow\zo^m\}$ is a sub-exponentially secure PRF. If 
    \[
    \Pr_{f\gets\cH, \ary x\gets(\{0,1\}^n)^k}[A(f,f(\ary x)) = \ary x'\land f(\ary x') = f(\ary x)]\ge \epsilon, 
    \]
    then 
    \[
    \Pr_{f\gets\cH, \ary y\gets(\{0,1\}^m)^k}[A(f,\ary y) = \ary x'\land f(\ary x') = \ary y]\ge \left(\frac{2^{\min\{n,m\}-m}}{\poly(n)}\right)^k\epsilon-2^{-\Omega(knm)}. 
    \]
\end{lemma}
\begin{proof}[Proof sketch]
We apply the similar proof, and get 
    \begin{equation*}
    \epsilon\le 2^{k(m-n)}\cdot \E_{f\gets\cH, \ary y}\left[{\sf Inv}_{A(f,\ary y)}\cdot \max_{\ary y}\{ \deg{f}{\ary y}\}\right]\le 2^{k(m-n)}\cdot \E_{f\gets\cH, \ary y}\left[{\sf Inv}_{A(f,\ary y)}\cdot \left(\max_y\{ \deg{f}{y}\}\right)^k\right]
    \end{equation*}
Using the same calculation as in Lemma~\ref{lem:invert_random_y}, 
\[
    \Pr_f[\max_y\{\deg{f}{y}\}\ge knm\cdot\max\{1,2^{n-m}\}]\le 2^{-\Omega(knm)}, 
    \]
    for a sufficiently large $\lambda = \poly(n,m,k)$. Eventually we have 
    \[
    \begin{split}
        \E_{f\gets\cH, \ary y}\left[{\sf Inv}_{A(f,\ary y)}\right] \ge \left(\frac{1}{knm\cdot \max\{2^{m-n},1\}} \right)^k(\epsilon-2^{-\Omega(knm)})\ge  \left(\frac{2^{\min\{n,m\}-m}}{knm}\right)^k\epsilon-2^{-\Omega(knm)}. 
    \end{split}
    \]
\end{proof}
For any $\ary y\in(\zo^m)^k$, let's define $l_{\ary y}$ to be the number of distinct entries in $\ary y$, and define the $l_{\ary y}$-ary singleton relation $\cR_{\ary y} = \{\ary z_{\ary y}\}$, where $\ary z_{\ary y}\in(\zo^m)^{l_{\ary y}}$ is the tuple obtained by deleting repeated entries of $\ary y$ after their first occurrences. Assume by contrapositive that $A$ breaks the $k$-fold one-wayness of $\cH$ with probability $2^{k(4r-\min\{n,m\})}$. By the above lemma, $A$ inverts $f$ on a random $\ary y$ with probability at least 
\[
2^{k(\min\{n,m\}-m-\Theta(\log n))}\cdot 2^{k(4r-\min\{n,m\})}\ge 2^{k(3r-m)}
\]
for $r = \omega(\log n)$. We show that there exists $\ary y^*$, $A$ inverts $\ary y^*$ with probability at least $2^{l_{\ary y}(2r-m)}$, thus breaking the $\cR_{\ary y}$-output-intractability of $\cH$. Assume there is no such $\ary y^*$. Then we can write
\[
\begin{split}
    \Pr_{f,\ary y}[{\sf Inv}_{A(f, \ary y)}] =& \sum_{d=1}^k \sum_{\ary y: l_{\ary y}=d}\Pr[\ary y]\cdot \Pr_f[{\sf Inv}_{A(f, \ary y)}]
    \le \sum_{d=1}^k\left(\sum_{\ary y: l_{\ary y}=d}\Pr[\ary y]\right)\cdot 2^{d(2r-m)}.
\end{split}
\]
One can upper bound 
\[
\Pr_{\ary y}[l_{\ary y} = d] <2^{-mk}\cdot \binom{k}{d}\cdot 2^{md}\cdot d^{k-d}<k^{2k}\cdot 2^{m(d-k)}. 
\]
Hence
\[
\Pr_{f,\ary y}[{\sf Inv}_{A(f, \ary y)}]< \sum_{d=1}^k\left(k^{2k}\cdot 2^{m(d-k)}\right)\cdot 2^{d(2r-m)}\le k^{2k}\cdot 2^{-mk}\sum_{d=1}^k2^{2dr}\le 2^{k(2r+O(\log k)-m)}. 
\]
Since $r = \omega(\log k)$, the last inequality contradicts to $A$ inverting $f(\ary y)$ with probability at least $2^{k(3r-m)}$.

\paragraph{Non-uniform security of $\cH$ from $\NP\not\subseteq_\inof \coNP/\poly$.}\phantomsection\label{par:oihf-nonuniform}All of our theorems prove security against PPT adversaries, assuming $\NP\not\subseteq_\inof \coAM$. We can prove security against non-uniform PPT adversaries, if we instead make the stronger assumption $\NP\not\subseteq_\inof \coNP/\poly$. The only change (e.g., in the proof of \cref{thm:OIHF}) is that both Arthur and Merlin need to hard-code the non-uniform adversary $A^*$. By ``Adleman's trick'' (\cite{4567965}), one can always remove randomness from an $\AM$ algorithm and get a non-deterministic circuit with a small blow-up. For example, we can use the following version of this trick, proved in \cite{FOCS:IlaLom25}.
\begin{lemma}[{\cite{4567965}}]
    Assume an $\AM$ circuit $C$ computes a function $f:\zo^n\rightarrow\zo$. Then there is a non-deterministic circuit computing $f$ of size at most $O(n\cdot|C|)$. 
\end{lemma}
Using this transformation, we end up getting a non-deterministic circuit of polynomial size to certify $\UNSAT$.

%% file: AI-disclosure.tex
\section{Statement on AI use}
The main theorems were proved by the authors without AI assistance in April--May 2026. ChatGPT 6 Astra was used to help write down the extension to PRPs; this was strongly suspected to work in advance by the authors as well as verified and re-written after the fact. ChatGPT 6 Astra was also used to help prepare this manuscript.